\documentclass[twocolumn, linenumbers]{aastex631}
\usepackage{amsmath}

\usepackage{csquotes} %
\usepackage{hyperref} %
\usepackage{xspace} %
\usepackage{CJK} %

\usepackage{xcolor}
\usepackage{pdfrender}

\newcommand{\Athenapp}{\texttt{Athena++}\xspace}
\newcommand{\suitename}[1]{\textsf{#1}}
\newcommand{\casename}[1]{\texttt{#1}}
\newcommand{\MBH}{M_{\rm BH}}
\newcommand{\epsilonSF}{\epsilon_{\rm SF}}
\newcommand{\ninit}{n_{\rm init}}
\newcommand{\tauSF}{\tau_{\rm SF}}
\newcommand{\nSNdot}{\dot{n}_{\rm SN}}
\newcommand{\RSNallow}{R_{\rm SN, allow}}
\newcommand{\RBondi}{R_{\rm Bondi}}
\newcommand{\tBondi}{t_{\rm Bondi}}
\newcommand{\RBondiinit}{R_{\rm Bondi}}  %
\newcommand{\tBondiinit}{t_{\rm Bondi}}  %
\newcommand{\MdotBondi}{\dot{M}_{\rm Bondi}}
\newcommand{\MdotEdd}{\dot{M}_{\rm Edd}}

\newcommand{\RSNcool}{R_{\rm SN,cool}}
\newcommand{\RSNBondi}{\mathcal{R}_{\rm SN/B}}

\newcommand{\Msun}{M_{\odot}}
\newcommand{\Msunperyr}{\Msun {\rm yr^{-1}}}
\newcommand{\percc}{{\rm cm^{-3}}}
\newcommand{\pc}{{\rm pc}}

\shorttitle{How SN Feedback Shapes BH Accretion}
\shortauthors{Chen \& Inayoshi}
\graphicspath{{figures/}}

\begin{document}
\begin{CJK*}{UTF8}{gbsn}

\title{From Quenching to Fueling:\\ How Supernova Feedback Shapes Black Hole Accretion in Galactic Nuclei}

\correspondingauthor{Kejian Chen, Kohei Inayoshi}
\email{kejian.chen.astro@gmail.com, inayoshi@pku.edu.cn}

\author[0009-0005-1831-3042]{Kejian Chen (陈可鉴)}
\affiliation{Kavli Institute for Astronomy and Astrophysics, Peking University, Beijing 100871, China}
\affiliation{Department of Astronomy, School of Physics, Peking University, Beijing 100871, China}

\author[0000-0001-9840-4959]{Kohei Inayoshi}
\affiliation{Kavli Institute for Astronomy and Astrophysics, Peking University, Beijing 100871, China}

\begin{abstract}

The presence of overmassive black holes (BHs) at high redshifts requires their rapid growth phases, particularly in the early seeding epochs.
However, cosmological, galaxy-scale simulations find that mass supply to the nucleus and sustained BH growth are severely quenched by supernova (SN) feedback, primarily because the dynamics of both accretion flows within the BH sphere of influence and individual SN remnants are not well resolved but are modeled with a sub-grid prescription.
We perform three-dimensional, high-resolution hydrodynamical simulations of SN-driven, multi-phase accretion, explicitly resolving both the BH Bondi radius ($\RBondi$) and the SN cooling and fadeaway radii ($\RSNcool, R_{\rm fade}$).
We find that the impact of SN feedback is not universally suppressive but instead depends on the spatial scale contrast $R_{\rm fade} / \RBondi$ and the SN overlap factor $Q$.
In low-density environments, SN remnants expand beyond the Bondi radius ($R_{\rm fade} \gtrsim 3\RBondi$), producing highly variable inflow and, when overlapping, global outflows that suppress BH feeding.
In dense environments, efficient cooling limits SN remnant expansion ($R_{\rm fade} \lesssim 3\RBondi$), allowing accretion to persist.
Strong SN feedback in this regime compresses the gas into dense cold structures that penetrate the hot medium, sustaining BH feeding and triggering compression-enhanced super-Eddington accretion.
We further demonstrate that the accretion dynamics show approximate similarity for BH masses from $10^4~\Msun$ to $10^6~\Msun$ when the dimensionless parameters are fixed, extending our results to the cosmological growth of supermassive BHs.
These findings provide a pathway for rapid BH growth in dense protogalactic nuclei and may explain the extreme nuclear environments inferred for a newly discovered population of little red dots.

\end{abstract}


\section{Introduction} \label{sec:introduction}
\end{CJK*}

Coevolution of supermassive black holes (SMBHs) with their host galaxies is one of the central themes of galaxy formation and cosmology.
Empirical scaling relations between the masses of SMBHs and their galaxy properties observed in the local universe (typically black hole-to-bulge stellar mass ratio of $\MBH/M_{\rm bulge} \sim 5\times 10^{-3}$)
suggest physical interactions between the two components \citep[e.g.,][]{Kormendy_2013_CoevolutionNot,Greene_2020}.
However, how and when the co-evolution features were established in cosmic history remain an unsolved puzzle.

In the early universe, SMBHs are observed as luminous quasars and active galactic nuclei (AGNs) rather than quiescent black holes (BHs) in the local universe.
High-redshift SMBHs tend to have masses significantly higher than what is expected from the local scaling relations; namely $\MBH/M_{\rm dyn} \sim 0.01-0.1$, where $M_{\rm dyn}$ is the [\ion{C}{2}]-based dynamical mass \citep[e.g., ][]{Wang_2013_StarFormation,Wang_2016_ProbingInterstellar,Izumi_2019_SubaruHighz}.
These populations are referred to as overmassive BHs.
Due to the limited sensitivity of telescopes, these observations are likely biased toward the most luminous and massive BH populations \citep[e.g., ][]{Ding_2023_DetectionStellar,Li_2025_TipIceberg}.
Recently, the James Webb Space Telescope (JWST) further pushed the frontier of discovery of fainter AGNs and revealed a large number of overmassive BHs \citep[e.g., ][]{Harikane_AGN_2023,Maiolino_2024_JADESDiverse,Pacucci_2023}.
In addition, JWST has also discovered a new type of AGNs known as little red dots \citep[LRDs;][]{Kokorev_2024,Matthee_2024,Labbe_2025}, which generally have compact morphology and prominent broad-line emission, indicating the presence of SMBHs at their centers.
SMBHs in LRDs are also reported to be extremely overmassive primarily due to non-detection of their host galaxies and high BH masses \citep[e.g.,][]{Kocevski_2025,Juodzbalis_Mdyn_2025,CH_Chen_2025,Taylor_2025a}, despite the ongoing debate on their physical nature \citep[see][for a review]{Inayoshi_Ho_2025} and the large uncertainties in single-epoch virial BH mass measurements \citep[e.g.,][]{Chen_2025_DustBudget,Rusakov_2026,Greene_2026,Umeda_2026,Sneppen_2026}.
Continuous discoveries of overmassive BHs at high redshifts even in the faint regimes offer hints to the early BH assembly and seed formation \citep[e.g.,][]{Inayoshi_ARAA_2020,Volonteri_2021}.

To better understand the origin of overmassive BHs and the SMBH-galaxy coevolution, cosmological hydrodynamic simulations have been widely adopted as a primary theoretical tool.
State-of-the-art cosmological simulations, including IllustrisTNG \citep{Pillepich_2018_SimulatingGalaxy,Pillepich_2018_FirstResults,Weinberger_2017_SimulatingGalaxy}, EAGLE \citep{Schaye_2015_EAGLEProject}, SIMBA \citep{Dave_2019_SimbaCosmological}, Horizon-AGN \citep{Dubois_2016_HorizonAGNSimulation,Volonteri_2016_CosmicEvolution}, and ASTRID \citep{Ni_2022_ASTRIDSimulation}, have made significant progress in providing insights into galaxy formation and evolution.
However, due to the huge dynamical range in both space and time and limited computational resources, these simulations need to rely on sub-grid models to account for small-scale physical processes such as SMBH accretion, AGN feedback, star formation, and stellar feedback \citep[e.g.,][]{DiMatteo_2008_DirectCosmological,Choi_2015_ImpactMechanical}.
The sub-grid models are phenomenologically parameterized, and the model parameters are often calibrated against a selected subset of low-redshift observables, most commonly the galaxy stellar mass function and, in some suites, galaxy sizes and SMBH mass--host-galaxy scaling relations \citep[e.g.,][]{Crain_2015_EAGLESimulations,Pillepich_2018_SimulatingGalaxy,Chaikin_2025_COLIBRECalibrating}.
Nevertheless, many other properties of simulated galaxies and SMBHs still deviate from observations, and also show divergent results across different simulations, depending on their different sub-grid models \citep[e.g.,][]{Kim_2014_AGORAHighresolution,Strawn_2024_AGORAHighresolution,Habouzit_2017_BlossomsBlack}.

Specifically, a common problem among these simulations is that they often struggle to reproduce the overmassive BHs observed at high redshift and instead tend to produce {\it undermassive} BH growth tracks \citep[e.g.,][]{Habouzit_2021_SupermassiveBlack,Habouzit_2022_CoevolutionMassive,Habouzit_2025_JWSTDetecting,Bower_2017_DarkNemesis,McAlpine_2018_RapidGrowth,Ni_2022_ASTRIDSimulation}.
A widely accepted scenario is that SMBH accretion is stunted by strong supernova (SN) feedback in early protogalaxies, where cold gas is expelled from the nuclear region by SN-driven outflows and the gas fuel for BH accretion is thus shut off.
The central BH can only grow efficiently and catch up with the local scaling relation when the host galaxy becomes massive enough to retain gas within its deep gravitational potential well \citep[e.g.,][]{Dubois_2015_BlackHole,Angles-Alcazar_2017_BlackHoles,Habouzit_2017_BlossomsBlack,Lapiner_2021_CompactiondrivenBlack}.

Despite significant progress in cosmological simulations, rapid growth of overmassive BHs remains difficult to reproduce. One possible reason is the treatment of unresolved accretion and feedback processes through sub-grid prescriptions.
The characteristic scale for SMBH accretion is the BH gravitational influence radius, or Bondi radius \citep{Bondi_1952_SphericallySymmetrical}:
\begin{align}
    \RBondi \equiv \frac{2 G \MBH}{c_{\rm s, \infty}^2},
\end{align}
where $\MBH$ is the BH mass and $c_{\rm s, \infty}$ is the sound speed of ambient gas.
Within the radius, the BH gravity dominates over the gas pressure and drives accretion.
Resolving gas dynamics at this scale and its interior is essential for accurately computing the accretion rate.
In most cosmological simulations, however, the Bondi radius of seed BHs ($\sim0.06-6~{\rm pc}$ for $\MBH\sim10^3-10^5~\Msun$ and ambient gas at $T\sim10^4~{\rm K}$) is much smaller than the characteristic spatial resolution (typically $\sim10^2-10^3~{\rm pc}$) \citep{Pillepich_2018_SimulatingGalaxy,Schaye_2015_EAGLEProject,Dave_2019_SimbaCosmological}.
As a compromise, accretion is implemented via sub-grid models, often using the Bondi-Hoyle-Lyttleton formula \citep{Bondi_1952_SphericallySymmetrical,Hoyle_1939_EffectInterstellar}, with some implementations adopting a boost factor to account for unresolved density structures \citep{Springel_2005_ModellingFeedback,Booth_2009_CosmologicalSimulations}.
These simplified treatments introduce large uncertainties: the effective accretion rate may vary by orders of magnitude depending on the boost factor, and additional effects such as turbulence, angular momentum, and magnetic fields are only approximately included \citep{Angles-Alcazar_2017_BlackHoles,Krumholz_2006_BondiHoyleAccretion,Rosas-Guevara_2015_ImpactAngular}.
Therefore, simulations may systematically underestimate (or misrepresent) the possible early super-Eddington growth episodes at the high-redshift universe \citep[e.g.,][]{Ohsuga_2005_SupercriticalAccretion,Jiang_2014,Inayoshi_2016_HyperEddingtonAccretion,Shi_2024}.

Another key scale is the SN cooling radius:
\begin{align} \label{eqn:RSN_cool}
    \RSNcool\simeq 4.8~\pc ~E_{51}^{0.29}n_2^{-0.42},
\end{align}
where $E_{\rm SN} = 10^{51}E_{51}~{\rm erg}$ is the SN energy and $n = 10^2 n_2~\percc$ is the ambient gas number density \citep{Draine_2011_PhysicsInterstellar,Kim_2015_MomentumInjection}.
This marks the end of the energy-driven Sedov-Taylor phase \citep{Sedov_1946_PropagationStrong,Taylor_1950_FormationBlast} and determines the momentum and hot-gas generation in the inter-stellar medium (ISM).
Cosmological simulations typically do not resolve parsec-scale SN remnants (even more difficult in denser environments).
Thus, SN feedback is applied using sub-grid prescriptions, such as thermal energy injection, momentum injection, or delayed cooling \citep{Stinson_2006_StarFormation,Agertz_2013_CompleteAccounting,Rosdahl_2017_SnapCrackle,Smith_2018_SupernovaFeedback}.
Moreover, SN feedback prescriptions are generally tuned and applied without resolving the BH accretion flow \citep[e.g.,][]{Hopkins_2018_HowModel}.
Therefore, how the Bondi-scale dense inflow interacts SN remnants remains unexplored.
Consequently, simulations may overestimate the ability of SNe to evacuate the nuclear feeding region, making overmassive BH growth tracks more difficult to reproduce.

To understand the rapid growth of SMBHs in the early universe, it is necessary to resolve both Bondi-scale accretion and the multiphase ISM structure generated by SN feedback.
In this work, we investigate the coupling between these processes using a suite of idealized, high-resolution hydrodynamic simulations.
Our calculations simultaneously resolve the Bondi radius and individual SN explosions, allowing us to follow the interaction between accretion inflows and SN-driven outflows over a dynamic range of $\sim 0.01-100~R_{\rm Bondi}$ and to measure the BH accretion rate in a sufficiently long duration.
We find that dense environments can sustain BH accretion even under strong SN feedback, and that the transition between suppressed and efficient growth is well described by a simple comparison of characteristic length scales.
Furthermore, when the ambient density is sufficiently high, SN feedback can promote BH growth by compressing gas into dense filaments and clumps that efficiently feed the BH, leading to super-Eddington accretion episodes.
These results suggest that SN feedback may not necessarily suppress rapid SMBH growth in the early universe.
Instead, under suitable conditions, SN feedback facilitates efficient accretion and offers a natural pathway toward the formation of overmassive BHs observed by JWST.

The rest of this paper is organized as follows.
In Section~\ref{sec:method}, we describe the numerical methods and simulation setup.
In Section~\ref{sec:typical_cases}, we present the simulation results of typical cases and investigate their dependence on key physical parameters.
In Section~\ref{sec:parameter_survey}, we explore the full parameter space and identify the critical conditions for rapid BH accretion under the SN feedback.
We also provide an analytical argument that explains the critical conditions based on a simple physical picture.
We further verify and extend this argument by scaling to different BH masses with a similarity transformation.
In Section~\ref{sec:discussion}, we discuss the implications of our results in the cosmological context.
Finally, we summarize our findings and conclude in Section~\ref{sec:summary}.

\vspace{5mm}
\section{Numerical Methods}\label{sec:method}

\subsection{Characteristic Scales}

We adopt the BH influence radius (i.e., the Bondi radius) as the characteristic length scale of the simulations.
The Bondi radius is defined as
\begin{align}
    \RBondi \equiv \frac{2 G \MBH}{c_{\rm s, \infty}^2} \approx 6.4 \left(\frac{M_5}{T_4}\right) {\rm pc},
\end{align}
where $c_{\rm s, \infty}=\sqrt{k_{\rm B}T_{\infty}/(\mu m_{\rm H})}$ is
the isothermal sound speed of gas unaffected by BH gravity,
$M_5 \equiv \MBH/(10^5 \, \Msun)$, and gas temperature is normalized as
$T_4 \equiv T_\infty / (10^4 \, {\rm K})$.
The corresponding sound-crossing timescale at the Bondi radius, which serves as a reference free-fall time, is
\begin{align}
    \tBondi \equiv \frac{\RBondi}{c_{\rm s, \infty}} \approx 0.54 \left(\frac{M_5}{T_4^{3/2}}\right) {\rm Myr}.
\end{align}

As a reference accretion rate, we use the isothermal Bondi accretion rate for spherical accretion of initially uniform gas \citep{Bondi_1952_SphericallySymmetrical},
\begin{align}
    \MdotBondi
    &= \pi e^{3/2}\rho_\infty \frac{G^2M_{\rm BH}^2}{c_{\rm s, \infty}^3}, \nonumber \\
    &\simeq 2.62 \times 10^{-3} ~\Msun~{\rm yr^{-1}}
    ~M_5^2 n_2 T_4^{-3/2},
\end{align}
where $\rho_\infty (=\mu m_{\rm H} n_\infty)$ is the ambient gas density and $n_2 \equiv n_\infty/(10^2~{\rm cm^{-3}})$.
For comparison, the Eddington accretion rate is defined as
\begin{align}
    \MdotEdd
    \equiv \frac{L_{\rm Edd}}{\epsilon_r c^2}
    \approx 2.2 \times 10^{-3}
    ~\Msun~{\rm yr^{-1}}
    ~M_5
    \left(\frac{\epsilon_r}{0.1}\right)^{-1},
\end{align}
where $L_{\rm Edd}=4\pi G \MBH c/\kappa_{\rm es}$ is the Eddington luminosity and $\epsilon_r$ is the radiative efficiency.

Throughout this work, these reference length, time, and rate scales are evaluated using the initial uniform gas temperature $T_{\rm init} = 10^4 ~{\rm K}$, although the gas temperature itself is evolved self-consistently during the simulations.

\subsection{Hydrodynamic Equations}
We perform a suite of 3D hydrodynamic simulations using \Athenapp \citep{Stone_2020_AthenaAdaptive}, which employs an unsplit Godunov method.
Among the methods provided by \Athenapp, we choose the combination of the piecewise linear reconstruction method (PLM), the Harten-Lax-van Leer-Contact (HLLC) Riemann solver, and the second order Runge-Kutta (RK2) time integrator to balance between speed and accuracy.

In this study, the following equations of hydrodynamics are solved:
\begin{align}
\frac{\partial \rho}{\partial t}+\nabla \cdot(\rho \boldsymbol{v}) & = \dot{\rho}_\mathrm{SN} \label{eq:EoC}\\
\frac{\partial \rho \boldsymbol{v}}{\partial t}+\nabla \cdot\left(\rho \boldsymbol{v} \boldsymbol{v} + P\mathbf{I}\right) & = \rho \boldsymbol{g} \label{eq:EoM}\\
\frac{\partial E}{\partial t}+\nabla \cdot\left[\left(E+P\right) \boldsymbol{v}\right] & = \rho \boldsymbol{v} \cdot \boldsymbol{g} + \dot{E}_\mathrm{SN} - Q_{-}\label{eq:EoE}
\end{align}
where $\rho, \boldsymbol{v}, P$ are the primitive variables of fluid; the mass density, velocity and pressure.
$\mathbf{I}$ is the identity tensor.
$E$  is the total energy density given by
\begin{align}
E=\frac{P}{\gamma-1}+\frac{1}{2} \rho v^{2},
\end{align}
with a specific heat index $\gamma = 5/3$.
The ideal-gas equation of state is adopted; $P = n k_{\rm B} T$ with total particle number density $n = \rho/(\mu m_{\rm H})$ and temperature $T$.
The mean molecular weight is fixed to $\mu = 0.6166$ for fully ionized gas.
The gravitational acceleration exerted by a BH with mass of $\MBH$ located at the center obeys the Newtonian law,
$\boldsymbol{g} = -G \MBH\boldsymbol{r}/r^3$.
In this work, we do not account for the host-galaxy potential and self-gravity of gas.

The right hand sides of Equations (\ref{eq:EoC}) and (\ref{eq:EoE}) include source terms that describe the mass and energy injection rate by SNe per volume ($\dot{\rho}_\mathrm{SN}$ and $\dot{E}_\mathrm{SN}$), and the energy loss rate per volume ($Q_{-}$).
The detailed implementation of these source terms are described in the following sections.
We also note that the effects of magnetic field, radiation transfer, and AGN feedback are neglected throughout this study, in order to focus on the physical coupling between BH gravitational attraction and SN feedback.
The effects neglected in this work will be left for future investigation.

\subsection{Supernova Feedback}

Supernovae explosions are modeled as a sequence of discrete events occurring at a constant time interval.
The SN rate density $\nSNdot$ (number of events per time and volume) is linked to the star formation rate density $\dot{\rho}_{\rm SF}$ through
\begin{align}
    \nSNdot = \frac{\dot{\rho}_\mathrm{SF}}{m_{\star/\rm SN}},
\end{align}
where $m_{\star/\rm SN} = 100 \, \Msun$ is the IMF-averaged stellar mass formed per core-collapse SN, corresponding to a Kroupa IMF \citep{Kroupa_2001_IMF,Kim_2017_TIGRESS}.
The star formation rate density is parameterized as
\begin{align}
    \dot{\rho}_{\rm SF} = \epsilonSF \frac{\rho}{\tau_{\rm ff}},
\end{align}
where $\tau_{\rm ff} = \sqrt{{3\pi}/{32 G \rho}}$ is the local free-fall timescale, and $\epsilonSF$ is the star formation efficiency per free-fall time.
The corresponding star formation timescale is therefore $\tauSF \equiv {\rho}/{\dot{\rho}_{\rm SF}} = {\tau_{\rm ff}}/{\epsilonSF}$.

In this study, we do not attempt to model the self-regulated cycle of star formation and SN feedback.
Instead, the SN rate density is treated as an independent control parameter that is fixed in both space and time within each simulation.
The value of $\nSNdot$ is determined from the initial uniform number density $n = n_{\rm init}$.
Taken together, we obtain
\begin{align}
    \nSNdot &= 2.32 \times 10^{-4}~{\rm pc^{-3}~Myr^{-1}} \nonumber \\
    &\quad\times n_2^{3/2} \epsilon_{\rm SF, -1}
    \left(\frac{m_{\star/\rm SN}}{100\,\Msun}\right)^{-1},
    \label{eqn:SN_rate_density}
\end{align}
where $n_2 \equiv \ninit/(10^2~\percc)$ and $\epsilon_{\rm SF, -1} \equiv \epsilonSF/10^{-1}$.

Each SN event injects thermal energy $E_{\rm SN}=10^{51}~{\rm erg}$ and ejecta mass $M_{\rm SN}=10~\Msun$ within a spherical region of radius $r_{\rm inj}$. Since we employ a multi-stage RK2 integrator, the source terms are added only at the final integration stage (see Section~3.2.3 of \citealt{Stone_2020_AthenaAdaptive} for details of the algorithm).
The injection radius is set to $r_{\rm inj} = 0.25 \RBondi \approx 1.6 M_5 \, \mathrm{pc}$. This choice ensures that the criteria proposed by \citet{Kim_2015_MomentumInjection} for convergence of momentum injection and cooling loss in SN remnants are satisfied.

The locations of SN events are randomly distributed with uniform probability within the sphere of radius $\RSNallow$.
To avoid numerical artifacts caused by SN explosions occurring too close to the computational boundary, we restrict the SN-allowed region to
\begin{align}
    \RSNallow = 0.75\times L/2,
    \label{eq:R_SN_allow}
\end{align}
where $L$ is the side length of the cubic simulation domain.
This setup provides a buffer zone between SN sites and the domain boundary. Since the SN distribution is artificially truncated at $\RSNallow$, we limit our analysis of gas dynamics to the region $r<\RSNallow$.

\subsection{Radiative Cooling}

Radiative cooling is modeled using the optically thin cooling rate
\begin{align}
    Q_{-}(n,T) = n_e n_{\rm H} \Lambda(T),
\end{align}
where $\Lambda(T)$ is the cooling function, $n_e$ and $n_{\rm H}$ are the electron and hydrogen number densities, respectively.
For $10^4~{\rm K} < T < 10^9~{\rm K}$, we adopt the collisional ionization equilibrium cooling curve from \citet{Dere_2009_CHIANTIAtomic} assuming solar photospheric metallicity, in alignment with \citet{Draine_2011_PhysicsInterstellar}.
At lower temperatures ($T<10^4 \, {\rm K}$), we use the fitting formula from \citet{cen_hydrodynamic_1992},
\begin{align}
    \Lambda(T) =\
    &\, 7.5 \times 10^{-19} \, {\rm erg~cm^{3}~s^{-1}} \notag \\
    &\times \left(1.0 + \sqrt{T/10^5\,{\rm K}}\right)^{-1} \exp\left(-\frac{118348 \,{\rm K}}{T}\right),
\end{align}
which describes collisional excitation cooling of atomic hydrogen. For $T>10^9~{\rm K}$, the cooling curve is extrapolated as $\Lambda(T)\propto T^{1/2}$ to account for bremsstrahlung cooling.

Radiative cooling is implemented using operator splitting, and the temperature evolution is solved with the algorithm of \citet{townsend_exact_2009}, which analytically integrates piecewise power-law cooling curves and provides good robustness and computational performance.

\subsection{Numerical Setup}

We perform our simulations using Cartesian grids to study turbulence in multi-phase interstellar media driven by multiple supernovae.
This choice of coordinates avoids preferred axes and coordinate singularities, allowing us to simulate turbulent gas dynamics\footnote{
    For resolving BH accretion more accurately, one typically employs spherical coordinates with a logarithmically spaced radial grid \citep[e.g.,][]{Vitello_1984_SphericalAccretion,Hu_2022_LongtermEvolution}.
    We have verified that the numerical resolution adopted here is sufficient for spherical accretion to converges to the analytical solution (see Appendix~\ref{appendix:Bondi}).
}.

The simulation box size $L$ is chosen so that the outer boundaries are sufficiently distant from the Bondi radius, and the total simulation time $t_{\rm sim}$ is long enough for the gas near the Bondi scale to approach a quasi-steady state.
As the common setup for all simulations, we set $L = 96 \RBondiinit \approx 616.9 M_5 \, {\rm pc}$, $t_{\rm sim} = 20 \tBondi \approx 10.87 M_5 \, {\rm Myr}$.
The radius within which SNe occur is therefore $\RSNallow = 36 \RBondi \approx 231.3 M_5 \, {\rm pc}$ (Equation~\ref{eq:R_SN_allow}).

To simultaneously resolve the large-scale environment and the gas dynamics near the central BH, we employ a static mesh refinement (SMR) technique.
The root grid consists of $128^3$ or $256^3$ cells divided into $4^3$ \texttt{MeshBlocks}.
At each refinement level, the central $2^3$ \texttt{MeshBlocks} are replaced by $4^3$ \texttt{MeshBlocks} self-similarly, doubling the resolution.
We use 6 refinement levels for the $128^3$ root grid and 5 for the $256^3$ root grid, both achieving the same finest resolution, $\Delta x_{\rm min} = 2^{-13}L \approx 1.17 \times 10^{-2} \RBondi \approx 7.53 \times 10^{-2} M_5 \, {\rm pc}$ at the center.

We initialize the simulations with a uniform gas distribution of density $\ninit$, temperature $T_{\rm init} = 10^4 \, {\rm K}$, and zero velocity.

\begin{figure}
    \centering
    \includegraphics[width=1\linewidth]{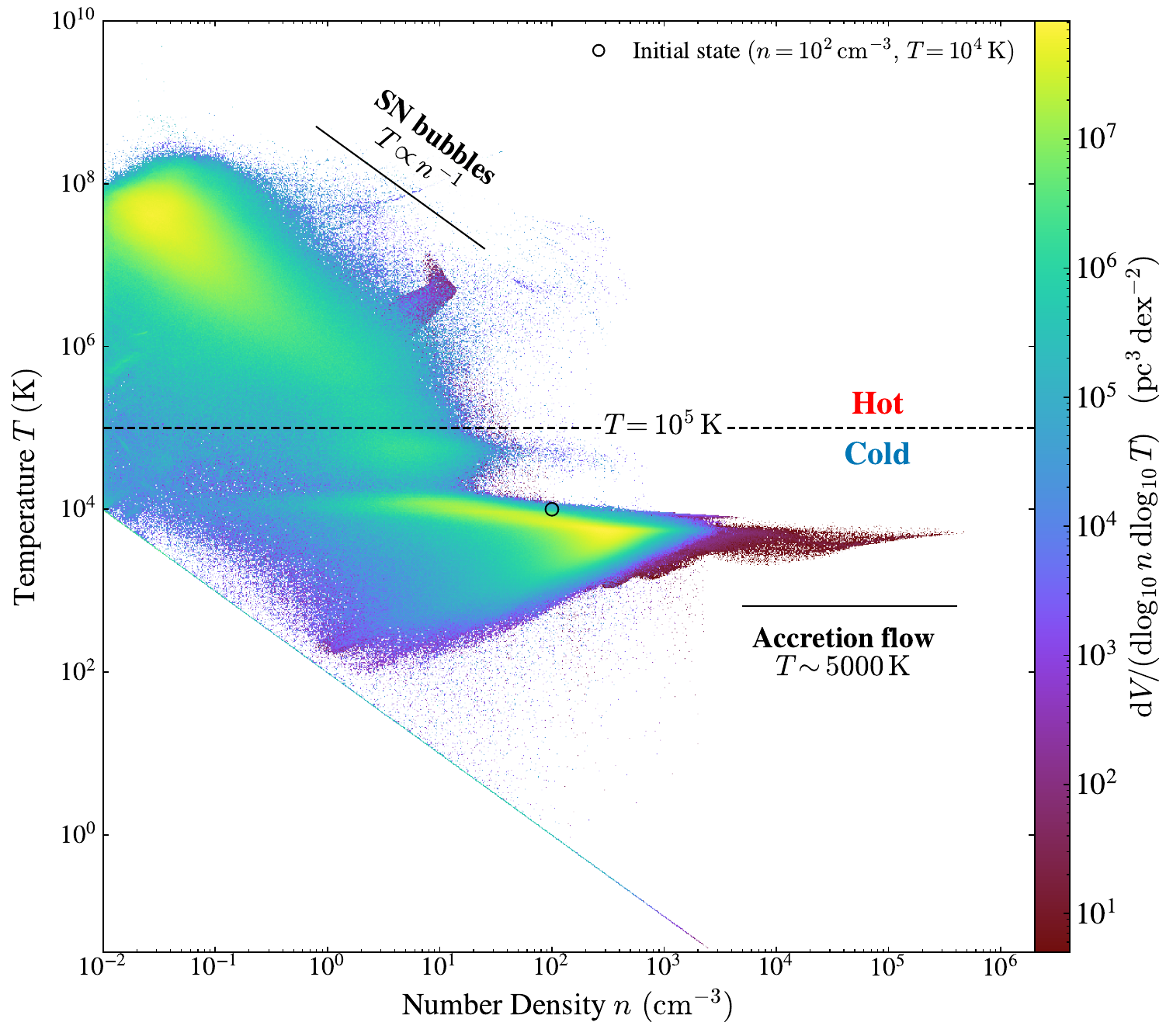}
    \caption{
        Phase diagram of gas number density $n$ and temperature $T$ in the fiducial simulation ($\MBH = 10^5~\Msun, \ninit = 10^2~\percc, \epsilonSF=10^{-1.0}$) at the final snapshot, $t = 20 \tBondi = 10.87~{\rm Myr}$, including gas within the analysis region $R_{\rm sink}<r<\RSNallow$.
        The color represents the volume distribution of gas in the $n$-$T$ plane.
        The circle marks the initial state, $n=10^{2}~\percc$ and $T=10^4~{\rm K}$.
        The horizontal dashed line separates different gas phases: cold phase ($T < 10^5~{\rm K}$) and hot phase ($T > 10^5~{\rm K}$).
        Most of the volume is occupied by hot, diffuse gas ($n \lesssim 10^{0}~\percc$, $T \sim 10^{6-8}~{\rm K}$) generated by overlapping SNe bubbles, with a diagonal branch that approximately follows the isobaric relation $n \propto T^{-1}$.
        On the other hand, a significant fraction of the volume is also filled with dense, cold gas ($n \gtrsim 10^{2}~{\rm cm}^{-3}$, $T \sim 5 \times 10^{3}~{\rm K}$) that continues to accrete onto the central BH with an isothermal profile.
    }
    \label{fig:phase_plot}
\end{figure}

To improve numerical robustness, we impose a density floor $n_{\rm floor} = 10^{-4} \ninit$, and a pressure floor $P_{\rm floor} = n_{\rm floor} k_{\rm B} T_{\rm init}$, scaled with $\ninit$.
These floors are sufficiently low that they do not affect the gas dynamics in the region of interest (see Figure \ref{fig:phase_plot}), but prevent unphysical negative values in high Mach number flows and strong shocks.

At the outer boundaries, we apply zero-gradient boundary conditions in order to permit both inflow driven by BH gravity and outflow generated by SN feedback.
This choice, combined with the SN placement restriction and the large box size ($\RBondi \ll \RSNallow < L/2$), minimizes the influence of boundary effects on the Bondi-scale accretion behavior.

Close to the central BH, we define a sink region of $r < R_{\rm sink} = 1.5 \times 10^{-2} \RBondi$.
Within this region, gas is removed in a manner where the momentum is reset to zero, the pressure is set to the floor $P_{\rm floor}$, and the density is adjusted so that the temperature is fixed to $T_{\rm sink} = 1\,{\rm K}$.
This prescription prevents artificial pressure buildup near the center and reproduces the expected behavior of Bondi accretion (see Section~\ref{appendix:Bondi}).
We record the mass, momentum, angular momentum accreted through the sink for post-processing analysis, while keeping the BH mass ($\MBH$) fixed throughout the simulation.

Feedback from BH accretion (e.g., radiation pressure, winds, or jets) is not included in this study.
These processes require additional subgrid modeling and higher spatial resolution at smaller scales, and are thus left for future work focused AGN feedback.

\begin{deluxetable*}{l|ccc|cc|cc|c}
    \tabletypesize{\scriptsize}
    \setlength{\tabcolsep}{3pt}
    \tablecaption{Summary of simulation cases and accretion results.}
    \label{table:simulation_suite}
    \tablehead{
    \colhead{Case} &
    \colhead{$\MBH$} &
    \colhead{$\ninit$} &
    \colhead{$\epsilonSF$} &
    \colhead{Res} &
    \colhead{SMR level} &
    \colhead{$\RSNBondi$} &
    \colhead{$Q$} &
    \colhead{$\langle\dot{m}_{\rm Bondi}\rangle$} \\
    \colhead{} &
    \colhead{$[\Msun]$} &
    \colhead{$[\percc]$} &
    \colhead{--} &
    \colhead{cells/axis} &
    \colhead{--} &
    \colhead{--} &
    \colhead{--} &
    \colhead{--}
    }
    \startdata
    \cutinhead{\suitename{High-Res}}
    \casename{HR\_n0\_eps-1.5} & $10^{5}$ & $10^{0}$ & $10^{-1.5}$ & 256 & 5 & $13.3$ & $0.4$ & $1.23$ \\
    \casename{HR\_n0\_eps-1.0} & $10^{5}$ & $10^{0}$ & $10^{-1.0}$ & 256 & 5 & $13.3$ & $1.27$ & $2.64\times10^{-4}$ \\
    \casename{HR\_n1\_eps-1.5} & $10^{5}$ & $10^{1}$ & $10^{-1.5}$ & 256 & 5 & $5.69$ & $0.419$ & $0.303$ \\
    \casename{HR\_n1\_eps-1.0} & $10^{5}$ & $10^{1}$ & $10^{-1.0}$ & 256 & 5 & $5.69$ & $1.33$ & $0.410$ \\
    \casename{HR\_n2\_eps-2.0} & $10^{5}$ & $10^{2}$ & $10^{-2.0}$ & 256 & 5 & $2.43$ & $0.139$ & $1.97$ \\
    \casename{HR\_n2\_eps-1.5} & $10^{5}$ & $10^{2}$ & $10^{-1.5}$ & 256 & 5 & $2.43$ & $0.439$ & $1.23$ \\
    \textpdfrender{TextRenderingMode=FillStroke,LineWidth=0.30bp}{\casename{HR\_n2\_eps-1.0}}
    & $10^{5}$ & $10^{2}$ & $10^{-1.0}$ & 256 & 5 & $2.43$ & $1.39$ & $1.64$ \\
    \casename{HR\_n2\_eps-0.5} & $10^{5}$ & $10^{2}$ & $10^{-0.5}$ & 256 & 5 & $2.43$ & $4.39$ & $11.2$ \\
    \casename{HR\_n3\_eps-1.5} & $10^{5}$ & $10^{3}$ & $10^{-1.5}$ & 256 & 5 & $1.03$ & $0.46$ & $3.44$ \\
    \casename{HR\_n3\_eps-1.0} & $10^{5}$ & $10^{3}$ & $10^{-1.0}$ & 256 & 5 & $1.03$ & $1.45$ & $16.1$ \\
    \cutinhead{\suitename{Paras-Survey}}
    \casename{PS\_n0\_eps-2.0} & $10^{5}$ & $10^{0}$ & $10^{-2.0}$ & 128 & 6 & $13.3$ & $0.127$ & $0.931$ \\
    \casename{PS\_n0\_eps-1.5} & $10^{5}$ & $10^{0}$ & $10^{-1.5}$ & 128 & 6 & $13.3$ & $0.4$ & $1.19$ \\
    \casename{PS\_n0\_eps-1.0} & $10^{5}$ & $10^{0}$ & $10^{-1.0}$ & 128 & 6 & $13.3$ & $1.27$ & $8.24\times10^{-3}$ \\
    \casename{PS\_n0\_eps-0.5} & $10^{5}$ & $10^{0}$ & $10^{-0.5}$ & 128 & 6 & $13.3$ & $4$ & $0.0100$ \\
    \casename{PS\_n1\_eps-2.0} & $10^{5}$ & $10^{1}$ & $10^{-2.0}$ & 128 & 6 & $5.69$ & $0.133$ & $1.70$ \\
    \casename{PS\_n1\_eps-1.5} & $10^{5}$ & $10^{1}$ & $10^{-1.5}$ & 128 & 6 & $5.69$ & $0.419$ & $0.362$ \\
    \casename{PS\_n1\_eps-1.0} & $10^{5}$ & $10^{1}$ & $10^{-1.0}$ & 128 & 6 & $5.69$ & $1.33$ & $0.168$ \\
    \casename{PS\_n1\_eps-0.5} & $10^{5}$ & $10^{1}$ & $10^{-0.5}$ & 128 & 6 & $5.69$ & $4.19$ & $0.0709$ \\
    \casename{PS\_n2\_eps-2.0} & $10^{5}$ & $10^{2}$ & $10^{-2.0}$ & 128 & 6 & $2.43$ & $0.139$ & $2.14$ \\
    \casename{PS\_n2\_eps-1.5} & $10^{5}$ & $10^{2}$ & $10^{-1.5}$ & 128 & 6 & $2.43$ & $0.439$ & $1.31$ \\
    \casename{PS\_n2\_eps-1.0} & $10^{5}$ & $10^{2}$ & $10^{-1.0}$ & 128 & 6 & $2.43$ & $1.39$ & $3.33$ \\
    \casename{PS\_n2\_eps-0.5} & $10^{5}$ & $10^{2}$ & $10^{-0.5}$ & 128 & 6 & $2.43$ & $4.39$ & $15.4$ \\
    \casename{PS\_n3\_eps-2.0} & $10^{5}$ & $10^{3}$ & $10^{-2.0}$ & 128 & 6 & $1.03$ & $0.145$ & $3.67$ \\
    \casename{PS\_n3\_eps-1.5} & $10^{5}$ & $10^{3}$ & $10^{-1.5}$ & 128 & 6 & $1.03$ & $0.46$ & $4.05$ \\
    \casename{PS\_n3\_eps-1.0} & $10^{5}$ & $10^{3}$ & $10^{-1.0}$ & 128 & 6 & $1.03$ & $1.45$ & $8.97$ \\
    \casename{PS\_n3\_eps-0.5} & $10^{5}$ & $10^{3}$ & $10^{-0.5}$ & 128 & 6 & $1.03$ & $4.6$ & $4.28$ \\
    \cutinhead{\suitename{Mass-Scaling}}
    \casename{MS\_M4} & $10^{4}$ & $5.04\times10^{4}$ & $8.83\times10^{-2}$ & 128 & 6 & $2.43$ & $1.39$ & $4.20$ \\
    \casename{MS\_M6} & $10^{6}$ & $1.98\times10^{-1}$ & $1.13\times10^{-1}$ & 128 & 6 & $2.43$ & $1.39$ & $1.42$ \\
    \cutinhead{\suitename{no-SN}}
    \casename{noSN\_n0} & $10^{5}$ & $10^{0}$ & $0$ & 128 & 6 & \nodata & $0$ & $1.41$ \\
    \casename{noSN\_n1} & $10^{5}$ & $10^{1}$ & $0$ & 128 & 6 & \nodata & $0$ & $1.78$ \\
    \casename{noSN\_n2} & $10^{5}$ & $10^{2}$ & $0$ & 128 & 6 & \nodata & $0$ & $2.18$ \\
    \casename{noSN\_n3} & $10^{5}$ & $10^{3}$ & $0$ & 128 & 6 & \nodata & $0$ & $2.60$ \\
    \enddata
    \tablecomments{The fiducial case is \casename{HR\_n2\_eps-1.0}. The \suitename{Mass-Scaling} suite uses \casename{PS\_n2\_eps-1.0} as its $10^5 \Msun$ anchor, which has the same physical parameters as the fiducial case.
    Res is the number of cells along one dimension of the root grid.
    The common setup is $L=96\RBondi$, $t_{\rm sim}=20\tBondi$, $\RSNallow=36\RBondi$, $r_{\rm inj}=0.25\RBondi$, and $R_{\rm sink}=0.015\RBondi$, with $\RBondi\simeq 6.43\,M_5\,\pc$ at the adopted initial temperature.
    The quantities $\RSNBondi$ and $Q$ are estimated for the initial uniform medium using Equations~(\ref{eqn:R_ratio}) and (\ref{eqn:Q_def}).
    The last column gives the time average of the sink accretion rate normalized by $\MdotBondi$ over $10\tBondi<t<20\tBondi$.}
\end{deluxetable*}

\begin{figure*}
    \centering
    \includegraphics[width=1\linewidth]{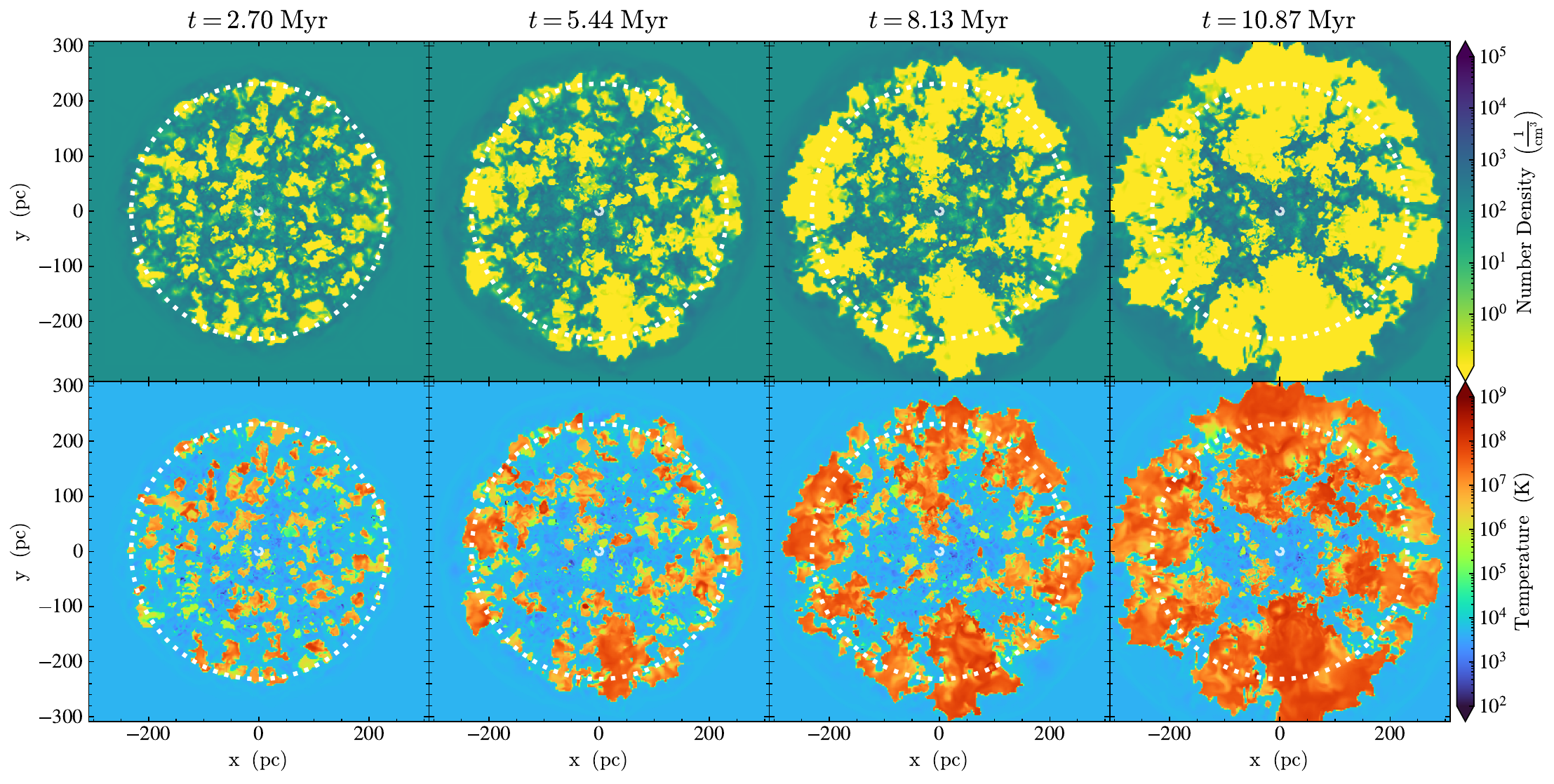}
    \caption{ %
        Time evolution of the gas number density (top row) and temperature (bottom row) in the fiducial simulation at four different epochs: $t \simeq 5,10,15,20 ~ \tBondi = 2.70,5.44,8.13,10.87~{\rm Myr}$ (from left to right).
        The large white dotted circle indicates the SN injection boundary ($\RSNallow$), and the small central circle marks the Bondi radius ($\RBondi$).
        As time progresses, individual SNe bubbles merge to form a volume-filling hot phase ($T \sim 10^{7-8}~{\rm K}$) that dominates the volume within $\RSNallow$.
        However, as shown in the density maps (top row), high-density cold gas structures persist and coexist with the hot phase, particularly in the vicinity of the black hole, allowing for efficient accretion even in the presence of strong SN feedback.
    }
    \label{fig:multi-var}
    \vspace{5mm}
\end{figure*}

\subsection{Simulation Suites} \label{subsec:setup}

We perform four suites of simulations, summarized in Table \ref{table:simulation_suite}. We control 3 individual parameters: the black hole mass $\MBH$, the star formation efficiency per free-fall timescale $\epsilonSF$, and the initial gas density $\ninit$.

We primarily focus on the parameter plane of $(\epsilonSF, \ninit)$ at $\MBH = 10^5 \, \Msun$, where we explore a wide range of $\epsilonSF \in [10^{-2.0},10^{-0.5}]$ and $\ninit \in [10^0, 10^3] \, \percc$.
The \enquote{fiducial case} is the \suitename{High-Res} model \casename{HR\_n2\_eps-1.0}, with $\MBH = 10^5 \, \Msun$, $\ninit = 10^2 \, {\rm cm^{-3}}$, and $\epsilonSF = 10^{-1.0}$.

The first suite of ten simulations (\suitename{High-Res}) is performed with resolution ${\rm Res} = 256$ and SMR level 5, to better resolve the SN bubbles and the turbulent accretion flow in the entire simulation domain.
In this suite, we focus on the fiducial case and explore the effects of varying $\epsilonSF$ and $\ninit$ independently.

The second suite (\suitename{Paras-Survey}) contains the full $4\times4$ grid of $\log_{10}(\ninit/\percc)\in\{0,1,2,3\}$ and $\log_{10}\epsilonSF\in\{-2.0,-1.5,-1.0,-0.5\}$ and applies a resolution ${\rm Res} = 128$ and SMR level 6, aiming to explore a broad parameter plane at $\MBH = 10^5 \, \Msun$.

The third suite (\suitename{Mass-Scaling}) varies the central BH mass from $\MBH = 10^4 \, \Msun$ to $\MBH = 10^6 \, \Msun$.
$\epsilonSF$ and $\ninit$ are scaled simultaneously, according to the similarity relation proposed in our analysis (see Section~\ref{sec:BH_mass_scaling}).

The fourth suite (\suitename{no-SN}) contains four controls at $\ninit=10^0,10^1,10^2,10^3~\percc$, with ${\rm Res}=128$ and SMR level 6, where SN feedback is disabled ($\epsilonSF=Q=0$), serving as a consistency check of the Bondi accretion solution and providing a baseline to compare the effects of SN feedback on the accretion rate (see Appendix~\ref{appendix:Bondi}).

\begin{figure*}
    \centering
    \includegraphics[width=1\linewidth]{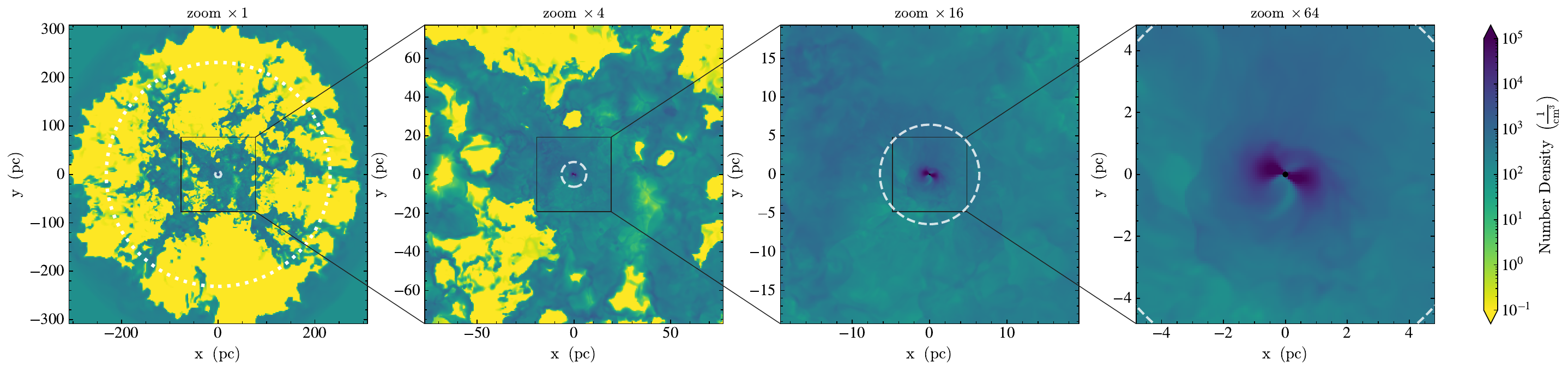}
    \caption{
        Multi-scale zoom-in view of the gas number density in the fiducial simulation ($\MBH = 10^5~\Msun, \ninit = 10^2~\percc, \epsilonSF=10^{-1.0}$) at $t = 20\tBondi = 10.87~{\rm Myr}$.
        The slices are taken at the $z=0$ plane.
        From left to right, the panels show the gas structure at successively smaller scales, ranging from the entire box scale ($L \simeq 617~{\rm pc}$) to the Bondi scale ($\RBondi = 6.4~{\rm pc}$).
        The white dotted circle in the leftmost panel marks the allowed region for SNe explosions, while the inner dashed circles indicate the Bondi radius $\RBondiinit$; the central black circle marks the sink region.
        Despite the large volume filling fraction of hot, diffuse gas (yellow regions, $n \sim 10^{-1}~\percc$) driven by overlapping SNe bubbles, dense filaments and clumps (dark green, $n \gtrsim 10^3~\percc$) are clearly visible in the central region enabling sustained fueling down to the Bondi scale.
        Within the Bondi scale, the space is filled with dense, cold gas ($n \sim 10^{4}~\percc$, $T \sim 10^{4}~{\rm K}$) that continues to accrete onto the central BH through an accretion disk.
    }
    \label{fig:multi-zoom}
\end{figure*}

\begin{figure*}[t]
    \centering
    \includegraphics[width=1.0\linewidth]{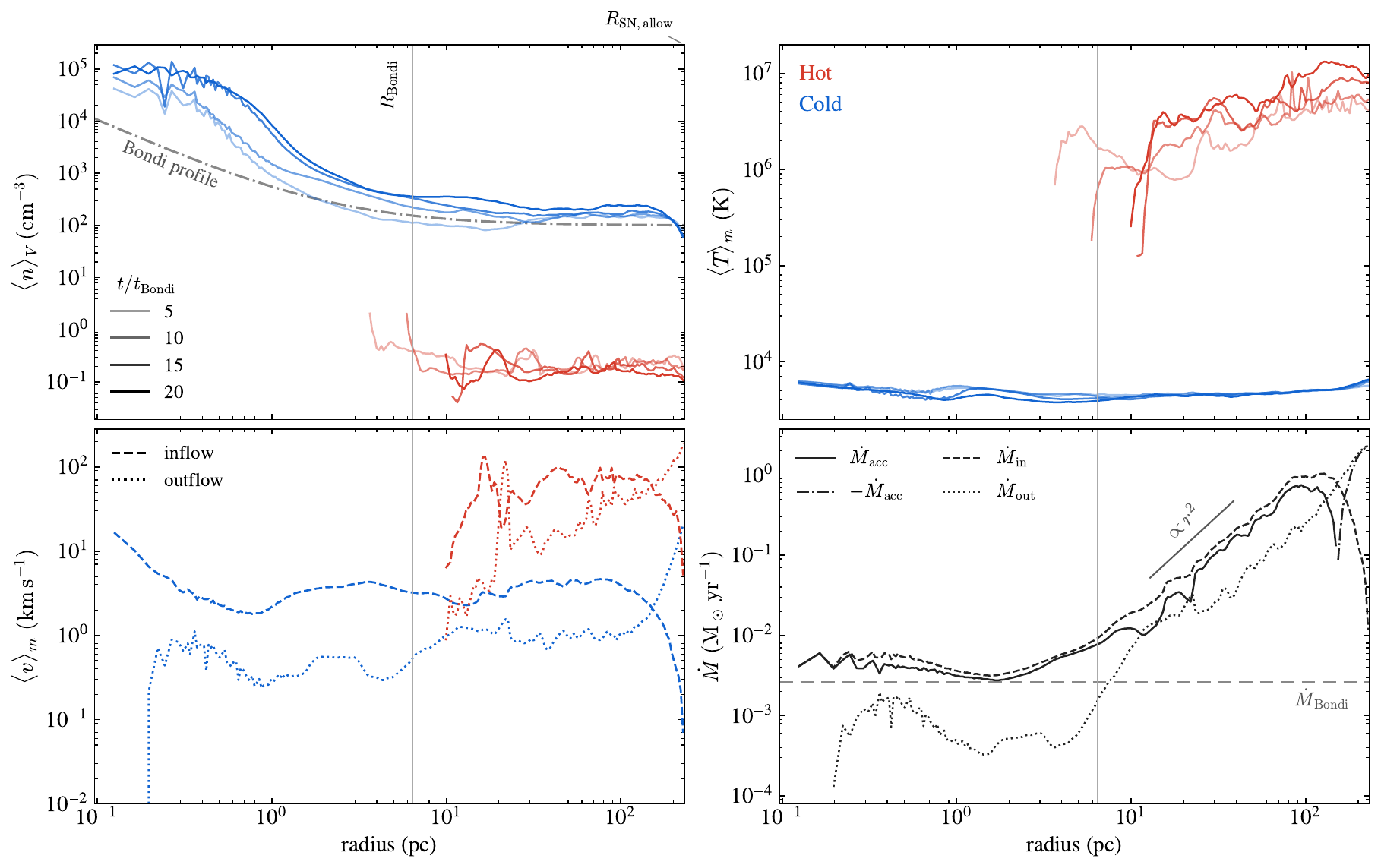}
    \caption{
        Spherically averaged radial profiles of gas properties in the fiducial simulation ($\MBH = 10^5~\Msun, \ninit = 10^2~\percc, \epsilonSF=10^{-1.0}$).
        The vertical thin lines mark the Bondi radius ($\RBondi \approx 6.4$~pc, inner) and the SN injection boundary ($\RSNallow$, outer).
        \textit{Top Row:} Time evolution of the volume-weighted number density (left) and mass-weighted temperature (right).
        The opacity of the curves corresponds to the four snapshots in Figure~\ref{fig:multi-var}, at $t \simeq 5,10,15,20 ~ \tBondi$ from light to dark color.
        The colors represent the cold phase (blue, $T<10^5$ K) and hot phase (red, $T>10^5$ K).
        The theoretical isothermal Bondi density profile is shown as the gray dash-dotted line for reference.
        Notably, the hot gas initially permeates the central region, but as the system evolves towards a steady state, the hot phase is excluded from the vicinity of the black hole, creating a clear phase separation where the cold phase dominates within the Bondi sphere.
        \textit{Bottom Row:} Kinematics and mass fluxes at the final snapshot ($t = 20 \tBondi$).
        The bottom-left panel shows the mass-weighted radial velocity.
        The cold gas is characterized by gravity-driven inflow (dashed), while the hot gas exhibits turbulent fast outflows (dotted) driven by SN blasts.
        The bottom-right panel displays the inflow (dashed), outflow (dotted), and net inflow (solid for positive, dot-dashed for negative) rates. The gray dashed line indicates $\MdotBondi$.
        A critical turning point exists at $R \simeq 25 \RBondi$.
        Outside this radius, the kinematics are chaotic with significant outflows; inside this radius, the flow is dominated by the net inflow of the cold phase, sustaining a high accretion rate despite the strong feedback.
    }
    \label{fig:radial_profile}
\end{figure*}

\section{Results for Representative Cases} \label{sec:typical_cases}

\subsection{Multiphase Accretion in the Fiducial Case} \label{sec:fiducial_simulation}

The fiducial simulation (\casename{HR\_n2\_eps-1.0}) adopts $\MBH = 10^5~ \Msun$, $\ninit = 10^2~\percc$, and $\epsilonSF = 10^{-1.0}$.
This specific parameter combination places the system in the high-density regime, where SN feedback and BH accretion are tightly coupled in an intriguing interplay.

Figure~\ref{fig:multi-var} presents the time evolution of gas density (top) and temperature (bottom), illustrating the transition from the initially uniform state to a highly turbulent, multi-phase state.
From $t=2.70~{\rm Myr}$ to $t=10.87~{\rm Myr}$, individual SN explosions create isolated hot cavities that progressively merge, forming a large-scale super-bubble with $T \sim 10^{7-8}~{\rm K}$ that fills much of the volume within $\RSNallow$.
Despite strong heating by SNe, the hot gas does not evacuate the dense component.
Instead, SN blast waves sweep up and compress the surrounding material into dense filaments and clumps.
Consequently, this process creates a multi-phase medium, where high-density cold structures ($n > \ninit$, $T \simeq 10^4 \, {\rm K}$) coexist within a hot, diffuse background ($n \ll \ninit$, $T \gtrsim 10^7 \, {\rm K}$).
This result demonstrates that thermal feedback in this regime is inefficient at fully disrupting the dense cold phase.

Figure~\ref{fig:multi-zoom} shows the gas-density distribution across different spatial scales at the end of the simulation ($t=10.87$~Myr).
On the scale of the full simulation box (leftmost panel), the volume is dominated by hot cavities shaped by a collection of overlapping SN bubbles, and the cold gas is distributed in the form of dense filaments and clumps.
Zooming toward the center, dense structures produced by SN-driven gas compression survive within the hot gas, form a connected network and fall inward under the black hole gravity.
Several SN bubbles are embedded in the dense gas, but are unable to disrupt the cold gas or prevent it from approaching the center.
These dense structures cool efficiently and transport gas down to the Bondi scale ($\RBondi \simeq 6.4~{\rm pc}$ indicated by the dashed circle), thereby providing a sustained fuel supply to the black hole.
On the smallest scale (rightmost panel), the maximum gas density reaches $\gtrsim 10^5~\percc$,  three orders of magnitude higher than the initial mean density.
At this scale, the inflow becomes highly anisotropic, forming narrow accretion streams and a rotationally supported disk.
Within this hierarchical inflow structure, the gas that actually enters the Bondi sphere is dominated by the compressed, high-density component generated by SN feedback, rather than by the mean density of the ambient medium.

The thermodynamic structure of this multiphase flow is summarized in Figure~\ref{fig:phase_plot}.
The distribution shows a clear phase separation around $T\sim10^5~{\rm K}$, motivating our division into cold and hot components.
Most of the volume lies on a hot, diffuse branch that approximately follows the isobaric relation $n\propto T^{-1}$, whereas the gas supplying the central region occupies a much smaller volume along a dense, nearly isothermal branch at $T\sim5\times10^3~{\rm K}$.
This separation shows how a volume-filling hot medium can coexist with the compact cold component that sustains the inflow toward the black hole.

To locate these two components radially and distinguish their kinematics, Figure~\ref{fig:radial_profile} presents the radial profiles of density, temperature, velocity, and mass flux.
We divide the gas into two temperature phases: the cold phase ($T < 10^5$ K, blue curves) and the hot phase ($T > 10^5$ K, red curves), as they exhibit distinct thermal and dynamical behaviors.
The top panels show the temporal evolution of the number density (left) and temperature (right) profiles at the four representative times (corresponding to the panels of Figure~\ref{fig:multi-var}).
At early times, SN feedback heats the gas nearly uniformly across a wide range of radii and the hot gas extends inside the Bondi sphere.
As the system evolves, hot bubbles are evacuated from the central region and ultimately disappear from within the Bondi radius.
This behavior results from the fact that the low-density, hot bubbles are inefficiently captured by the gravitational potential of the black hole and instead transported outward by buoyancy.
In contrast, the cold component becomes increasingly concentrated toward small radii under the influence of black hole gravity.
Within the Bondi radius, its density profile approximately follows $n\propto (1+\RBondi/r)^{3/2}$, consistent with the expected form for spherical accretion (dotted-dashed curve).
Moreover, at larger radii ($r \sim 10^2~{\rm pc}$), the density of cold gas increases from the initial value by a factor of $\sim 2.5$ due to compression by SN-driven shocks.
As a result of both large-scale compression and gravitational concentration toward the center, the cold gas density rises to $n \sim 10^5~{\rm cm^{-3}}$ at the innermost radius of the simulation.

\begin{figure*}
    \centering
    \includegraphics[width=0.8\linewidth]{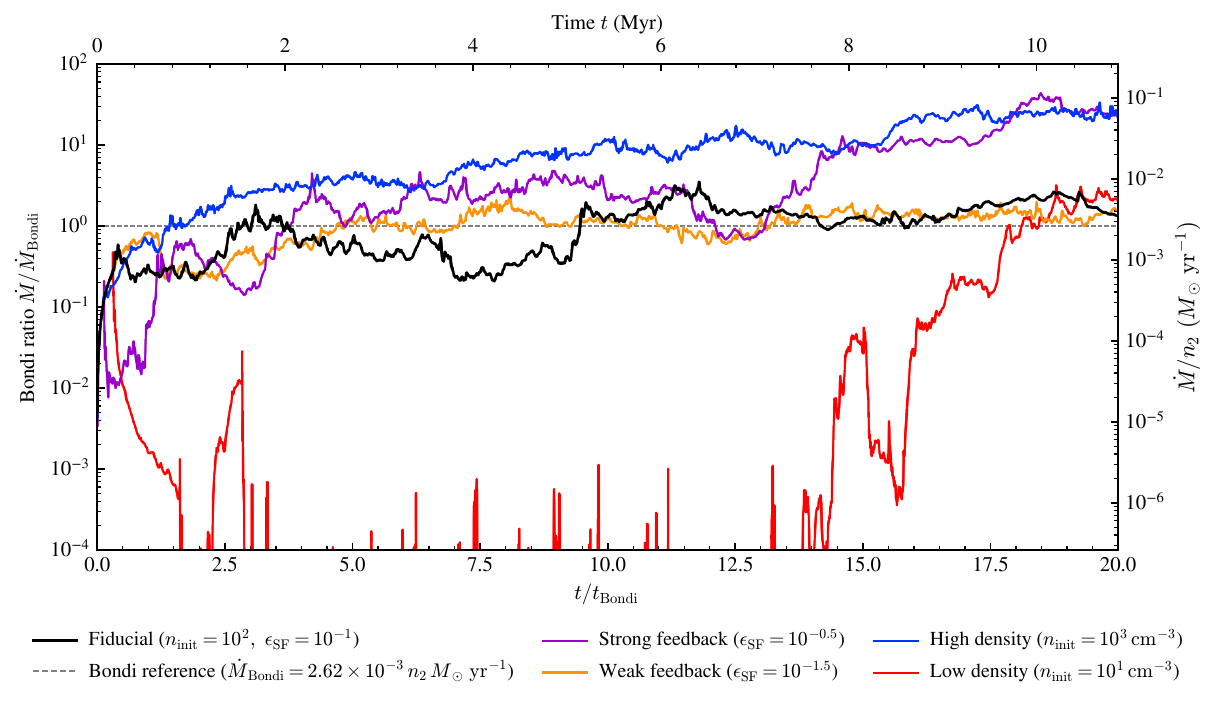}
    \caption{
    Time evolution of the Bondi-normalized accretion rate ($\dot{m}_{\rm Bondi} \equiv \dot{M}/\MdotBondi$) for five representative simulations in the \suitename{High-Res} suite, centered on the fiducial case \casename{HR\_n2\_eps-1.0} (black).
    Each case is normalized by its Bondi accretion rate (dashed), $\MdotBondi\simeq2.62\times10^{-3}n_2~\Msunperyr$.
    Both the time and the accretion rate are shown in Bondi units and physical units.
    The purple and orange lines represent strong ($\epsilonSF=10^{-0.5}$) and weak ($\epsilonSF=10^{-1.5}$) feedback at $\ninit=10^2\,{\rm cm}^{-3}$, respectively.
    With weak feedback, the accretion remains close to the Bondi rate with small perturbations, while strong feedback enhances accretion significantly above the Bondi rate.
    The red and blue lines illustrate the density dependence under fixed feedback strength ($\epsilonSF = 10^{-1.0}$): the low-density case ($\ninit=10^1\,{\rm cm}^{-3}$, red) shows huge fluctuation and prolonged suppression, while the high-density case ($\ninit=10^3\,{\rm cm}^{-3}$, blue) remains resilient against SN feedback and continuously sustains a high accretion rate.
    }
    \label{fig:hst}
\end{figure*}

\begin{figure*}
    \centering
    \includegraphics[width=1\linewidth]{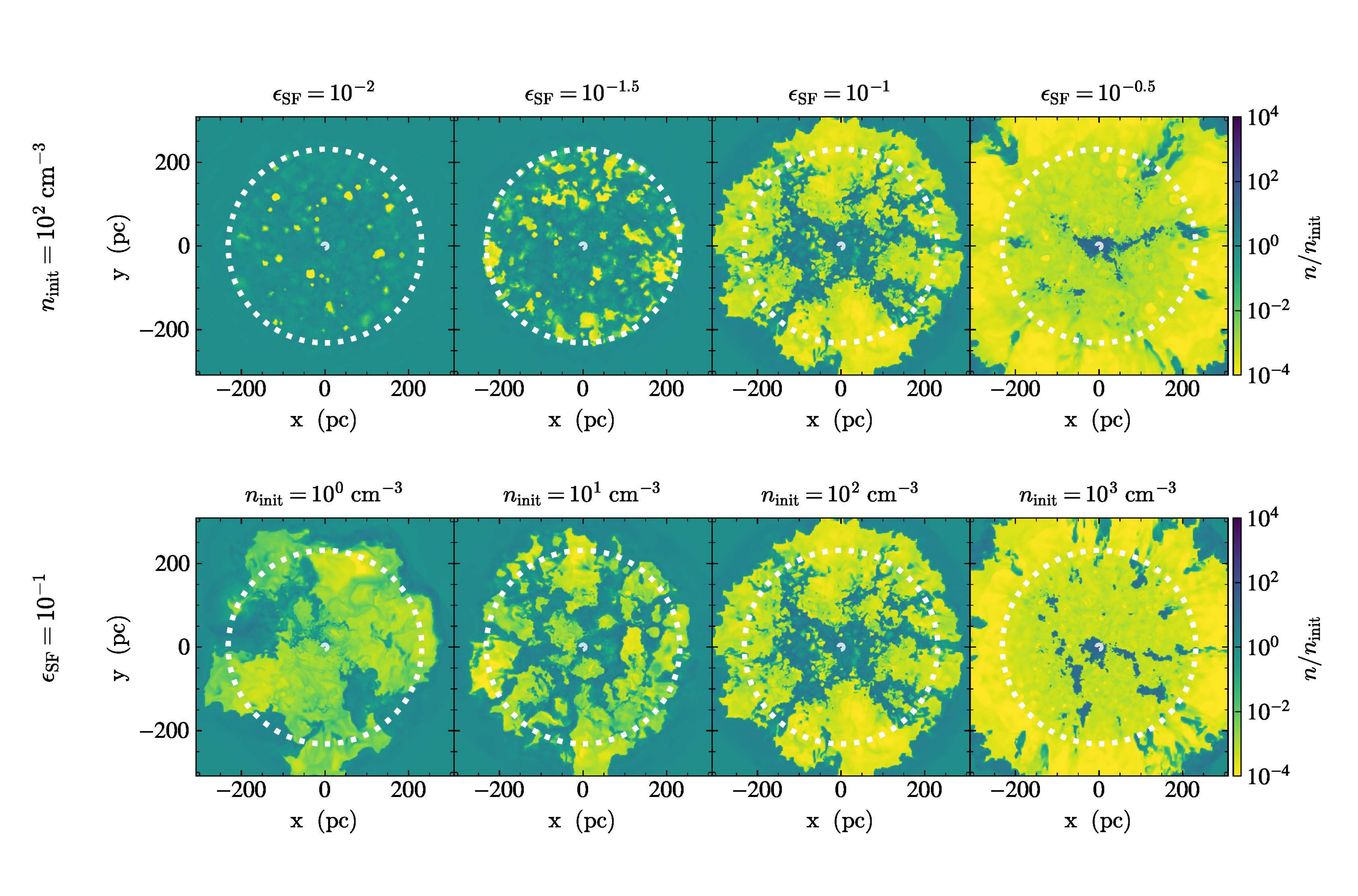}
    \caption{
        Dependence of gas morphology (colored by $n/\ninit$) on key physical parameters $\epsilonSF$ and $\ninit$ at $20\tBondi$.
        All cases shown adopt ${\rm Res}=256$ and SMR level 5.
        \textit{Top Row}: Effect of varying star formation efficiency $\epsilonSF$ (i.e., feedback strength) at fixed initial density $\ninit = 10^2~\percc$.
        From left to right, $\epsilonSF$ increases from $10^{-2.0}$ to $10^{-0.5}$.
        As feedback strengthens, the gas transitions from a near-uniform state to a porous, multi-phase structure with volume-filling hot bubbles and highly compressed dense filaments.
        \textit{Bottom Row}: Effect of varying initial gas density $\ninit$ at fixed feedback efficiency $\epsilonSF = 10^{-1.0}$.
        From left to right, $\ninit$ increases from $10^0$ to $10^3~\percc$.
        At low density, a few bubbles expand to large sizes and clear the central region (suppression).
        At high density, significantly overlapped hot bubbles occupy most of the volume, while dense cold clumps and filaments continue to fuel the black hole efficiently (enhancement).
    }
    \label{fig:1d_paras_effect}
\end{figure*}

The bottom-left panel shows the radial velocity profiles at the end of the fiducial simulation:
inflow with $v_r<0$ (dashed) and outflow with $v_r>0$ (dotted).
The velocity of the hot component is highly irregular over $10\lesssim r/\pc \lesssim 200$,
reflecting turbulent motions and intermittent outflows driven by SN feedback.
Thus, the hot phase does not establish a coherent inflow toward the black hole.
In contrast, the cold component exhibits a more organized flow pattern.
Within the SN feedback injection radius ($\RSNallow$), the inflow velocity generally dominates the outflow velocity and remain close to the sound speed of the cold gas.

The bottom-right panel displays the radial distribution of the mass flux:
the mass inflow ($\dot{M}_{\rm in}$; dashed) and outflow rates ($\dot{M}_{\rm out}$; dotted) defined by
\begin{align}
    \dot{M}_{\rm in}  &= r^2 \int \rho  \max (-v_r, 0) {\rm d}\Omega \\
    \dot{M}_{\rm out} &= r^2 \int \rho  \max (v_r, 0) {\rm d}\Omega
\end{align}
where $\dot{M}_{\rm in},\dot{M}_{\rm out} \ge 0$.
We also show the net accretion rate defined by $\dot{M}_{\rm acc}\equiv \dot{M}_{\rm in}-\dot{M}_{\rm out}$ (solid).
Outside the Bondi radius, both inflows and outflows are present and their rates decrease
towards the center roughly following $\propto r^2$, while the inflow rate dominates at most radii inside $\RSNallow$.
In this range, the density and velocity of the cold gas (for both inflow and outflow components) are
nearly constant with radius, so the $r^2$-dependence mainly reflects the geometric area effect.
Stochastic SN events kick cold gas both inward and outward.
Only a fraction of gas that enters the gravitational influence radius ultimately feeds the black hole.
Within the Bondi radius, the outflow rate further decreases toward the center, whereas the inflow rate (and thus the net accretion rate) becomes nearly constant around $\sim 5 \times 10^{-3}~M_\odot~{\rm yr}^{-1}$.
This value roughly agrees with the Bondi accretion rate estimated using the external density enhanced by SN-driven compression.

Finally, Figure~\ref{fig:hst} presents the time evolution of the mass accretion rate onto the BH (i.e., the sink region) normalized by the Bondi rate for the fiducial case (black curve).
Initially, the accretion rate rapidly rises to $\sim 0.5~\MdotBondi$, reflecting the onset of gravitational infall.
At $t \gtrsim 0.25~{\rm Myr}$, the rate declines when the first generation of SNe begins to disturb the gas near the Bondi radius.
However, despite the frequent SN explosions, the accretion rate recovers repeatedly while showing significant short-timescale fluctuations driven by stochastic feedback events.
At $t\gtrsim5~{\rm Myr}$, the accretion rate fluctuates around and exceeds
the reference Bondi rate.
As described above, such enhancement occurs mainly because SN-driven compression at the interfaces of overlapping remnants produces dense, filamentary cold gas (see Figures~\ref{fig:multi-var} and \ref{fig:multi-zoom}).
These compressed structures increase the effective density at the Bondi radius and sustain a higher inflow rate (see the density profile in Figure~\ref{fig:radial_profile}).
At late times, the accretion rate reaches $\sim1$--$3\MdotBondi$, corresponding to $\sim1$--$4\MdotEdd$ (Eddington accretion rate).

\subsection{The Effect of Supernova Feedback Strength}

To isolate the effect of SNe feedback strength, we fix the initial gas density at $\ninit = 10^2~\percc$ and vary the star formation efficiency $\epsilonSF$ from $10^{-2.0}$ to $10^{-0.5}$.
Correspondingly, the star-formation timescale $\tauSF=\tau_{\rm ff}/\epsilonSF$ varies from approximately $655~{\rm Myr}$ to $20.7~{\rm Myr}$.

The top-row panels of Figure~\ref{fig:1d_paras_effect} illustrate the gas morphology at the end of the simulation with increasing $\epsilonSF$.
At the lowest efficiency ($\epsilonSF = 10^{-2.0}$; $\tauSF \simeq 655~{\rm Myr}$), due to the relatively long intervals between successive SNe events, individual blast waves dissipate before another explosion occurs nearby, resulting in isolated bubbles that minimally disturb the ambient medium.
In this regime, the gas remains largely uniform with only moderate perturbations from weak SN feedback, and accretion proceeds in a manner similar to the classical Bondi solution.

As $\epsilonSF$ increases, the number of SNe events increases and more explosion energy is injected into the surrounding medium.
For $\epsilonSF \gtrsim 10^{-1.0}$, blast waves begin to overlap, and a subsequent SN can occur within a pre-existing SN bubble more frequently, as shown in the fiducial case (see Figure~\ref{fig:multi-var}).
In this case, the blast waves propagate much faster and dissipate less energy in the low-density medium, the hot bubbles continue to merge and expand, eventually filling most of the volume and producing a highly porous medium dominated by hot bubbles.
Nevertheless, the qualitative trend found in the fiducial case is preserved even at higher star-forming efficiencies.
Dense cold structures survive and remain concentrated toward the center without being expelled by SN feedback.
The Bondi sphere ($R < \RBondi$) continues to be filled with dense cold gas, while hot gas dominates only at larger radii.

The dependence of the accretion rate on the feedback strength is presented in Figure~\ref{fig:hst}.
For the weak feedback case ($\epsilon_{\rm SF} = 10^{-1.5}$; orange), the accretion history exhibits relatively small variations, and the accretion rate remains nearly constant around the Bondi value.
On the other hand, the strong feedback case ($\epsilon_{\rm SF} = 10^{-0.5}$; purple) shows larger variability.
Frequent SNe strongly perturb the gas near the Bondi radius, leading to intermittent but substantial enhancements of the accretion rate through SN-driven compression.
In this case, the late-time rate reaches $\sim10$--$40\MdotBondi$ (tens of $\MdotEdd$) and sustains a super-Eddington phase for at least several Myr.

\subsection{The Effect of Initial Gas Density}

The bottom-row panels of Figure~\ref{fig:1d_paras_effect} show how the gas morphology depends on the initial density $\ninit$, ranging from $10^0$ to $10^3~\percc$,
for a fixed star formation efficiency at $\epsilonSF = 10^{-1.0}$.

In the low-density regime ($\ninit = 1-10~\percc$), SN events are relatively rare because of the low star formation rate ($\nSNdot \propto \ninit^{3/2}$; see Equation~\ref{eqn:SN_rate_density}).
However, individual SN blast waves expand efficiently into the low-density medium, creating a few large, over-pressurized bubbles ($R_{\rm fade}\propto n^{-0.37}$; see Equation~\ref{eqn:SN_fade}).
Since these bubbles exceed the gravitational influence radius, black hole gravity can barely confine them, and the heated gas contributes little to accretion within the Bondi radius.
As shown in Figure~\ref{fig:hst} (low-density; red curve), the accretion history exhibits large variability with amplitudes of $\gtrsim 1-2$ dex.
These strong fluctuations are mainly driven by the intermittent passage of large SN bubbles across the Bondi scale, which episodically disrupt the inflow.
In this case, the accretion rate remains well below the Bondi rate for most of the simulation, despite the recovery near the end due to an occasional passage of the dense structure.

For higher values of $\ninit$ ($= 10^2-10^3~\percc$), the system becomes qualitatively different.
Owing to efficient radiative cooling ($\tau_{\rm cool} \propto n^{-1}$), individual SN bubbles remain confined to scales comparable to or smaller than $\RBondi$.
On the other hand, the higher density leads to a higher SN rate, which produces a porous, multi-phase medium.
In the high density case, even though the SN super-bubble has occupied most of the volume, the black hole is still continuously fed by the dense clumps at a rate well above the Bondi rate ($\sim 20 \MdotBondi$, see the blue curve in Figure~\ref{fig:hst}) at late times, and exhibits only moderate fluctuations in its accretion rate.

\section{Parameter Survey} \label{sec:parameter_survey}

In this section, we extend our analysis to the full parameter space of ($\epsilonSF$, $\ninit$) and explain the observed trends using analytical arguments.
We further demonstrate a similarity transformation that enables us to generalize our results to different black hole masses.

\subsection{Four Accretion Regimes at Fixed Black Hole Mass}
\label{sec:mbh1e5}

\begin{figure*}[htbp]
    \centering
    \includegraphics[width=0.9\linewidth]{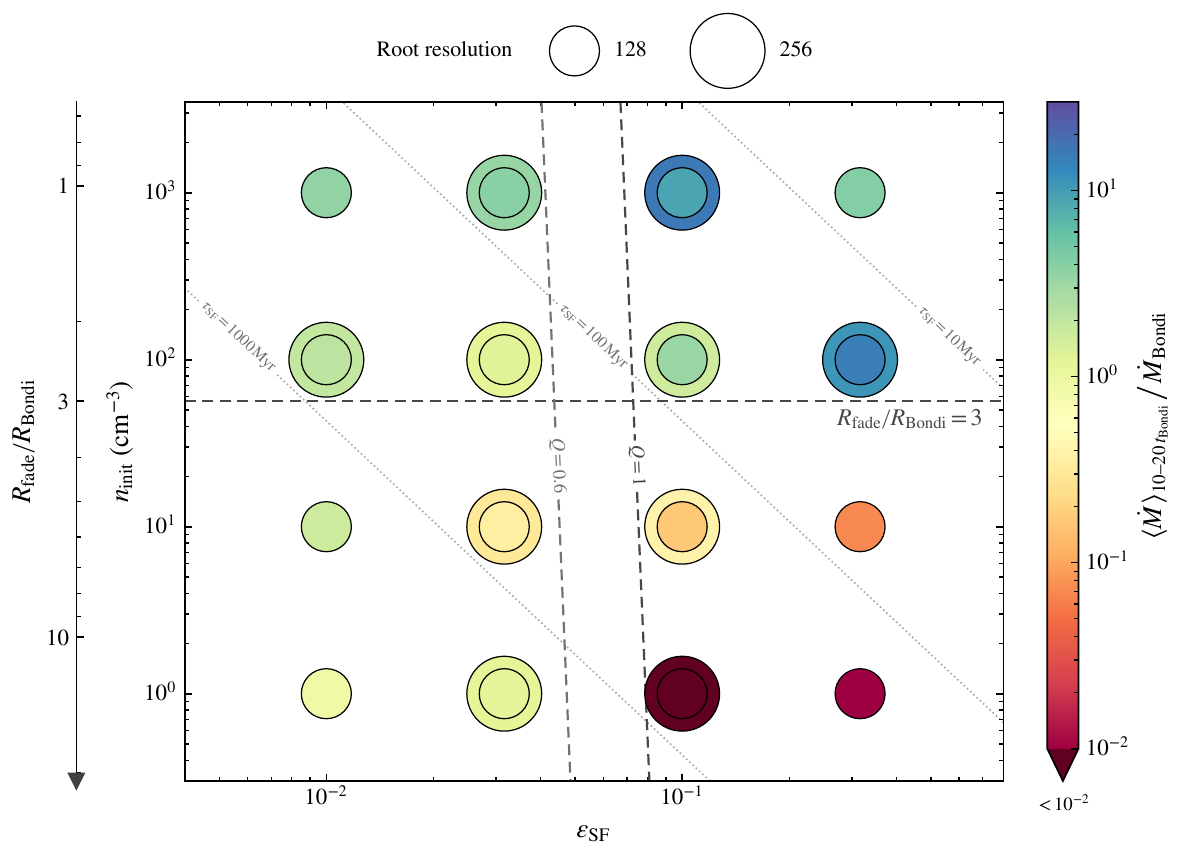}
    \caption{
        The Bondi-normalized accretion rate $\dot{m}_{\rm Bondi} \equiv \dot{M}/\MdotBondi$ in the parameter space of initial gas density $\ninit$ and star formation efficiency $\epsilonSF$ (which reflects the SNe feedback strength).
        The color in each circle represents the time-averaged accretion rate over $10\tBondi<t<20\tBondi$ ($\simeq 5.44$--$10.87~{\rm Myr}$).
        Circle size indicates the root grid resolution: small circles show the 16 \suitename{Paras-Survey} cases (${\rm Res}=128$, SMR level 6), and large outer circles show the 10 \suitename{High-Res} runs (${\rm Res}=256$, SMR level 5).
        Dotted lines show constant star formation timescales $\tauSF = 10, 100, 1000~{\rm Myr}$.
        Dashed contours of the SN overlap factor at $Q=0.6$ and $Q=1$ indicate the approximate transition between the regimes of weak (left) and strong (right) feedback.
        On the left, we also show the theoretical estimate $\RSNBondi \equiv R_{\rm fade}/\RBondi$, i.e., the scale contrast between SN fadeaway radius and BH Bondi radius,  for a uniform ambient ISM of number density $\ninit$.
        The horizontal dashed line marks $\RSNBondi=3$.
        Notably, two distinct regimes of accretion behavior are observed.
        In the low-density regime (bottom rows), strong SNe feedback (towards the right) suppresses BH accretion, as indicated by the transition to red/dark red colors.
        Contrarily, in the high-density regime (top rows), strong feedback leads to \textit{enhanced} accretion, with rates exceeding the Bondi rate (blue/purple circles), due to the formation of dense, compressed clumps that efficiently feed the black hole.
    }
    \label{fig:paras_survey_Bondi_ratio}
\end{figure*}

Figure~\ref{fig:paras_survey_Bondi_ratio} summarizes the results of our parameter survey, in which we vary the initial gas density $\ninit$ from $10^0$ to $10^3~\percc$, and the star formation efficiency (per free-fall time) $\epsilonSF$ from $10^{-2.0}$ to $10^{-0.5}$, at a fixed black hole mass of $\MBH = 10^5 \, \Msun$.
Two suites of simulations are overlaid together:
the \suitename{Paras-Survey} suite (smaller circles) contains 16 models on this $4\times4$ grid, complemented by ten \suitename{High-Res} cases (larger circles; previously discussed in Section~\ref{sec:typical_cases}) sampling the same parameter plane.
The consistency between the two suites demonstrates the resolution convergence of our results.

For each case, the color-scale indicates the Bondi-normalized accretion rate (i.e., the \enquote{Bondi ratio}) $\dot{m}_{\rm Bondi} \equiv \dot{M}/\MdotBondi$ averaged over $10 \text{--} 20 \, \tBondi$ ($\simeq 5.44 \text{--} 10.87~{\rm Myr}$).
The red colors indicate cases where the accretion rate is deeply suppressed below the Bondi rate, while blue/purple colors indicate cases where the accretion rate largely exceeds the Bondi rate.

Looking at Figure~\ref{fig:paras_survey_Bondi_ratio}, we observe that transitions occur when $\epsilonSF$ rise across somewhere between $10^{-1.5}$ and $10^{-1.0}$.
This transition also exhibits a clear dichotomy between low-density and high-density regimes, roughly separated by $\ninit \sim 10^{1-2}~\percc$.
Therefore, the accretion behavior can be classified into four quadrants in the ($\epsilonSF$, $\ninit$) parameter plane.
To understand the physics underlying these phenomena, we find several key dimensionless parameters that characterize the interaction between SN feedback and the accretion flow:

First, the impact of individual SN explosions versus the gravitational influence of the BH can be characterized by the ratio of the bubble scale to the Bondi radius.
According to the classical theory of SN remnant evolution \citep[i.e.,][]{Draine_2011_PhysicsInterstellar,Kim_2015_MomentumInjection}, as the SN remnant evolves, radiative cooling eventually becomes significant at $\RSNcool$ (Equation~\ref{eqn:RSN_cool}), while the bubble continues to expand until its shock slows down to the ambient sound speed and then fadeaway.
The corresponding fadeaway radius and time are given by

\begin{equation} \label{eqn:SN_fade}
\begin{aligned}
R_{\rm fade} &\simeq 15.60~\pc~n_2^{-0.37} T_4^{-1/5} E_{51}^{0.32},\\
t_{\rm fade} &\simeq 0.376~{\rm Myr}~n_2^{-0.37}T_4^{-7/10} E_{51}^{0.32}.
\end{aligned}
\end{equation}
Comparing the characteristic scales with the Bondi radius gives
\begin{equation} \label{eqn:R_ratio}
\begin{aligned}
    \frac{\RSNcool}{\RBondi} &\simeq 0.75\, n_2^{-0.42} M_5^{-1} T_4 E_{51}^{0.29}, \\
    \RSNBondi \equiv \frac{R_{\rm fade}}{\RBondi} &\simeq 2.43 \, n_2^{-0.37} M_5^{-1} T_4^{4/5} E_{51}^{0.32}.
\end{aligned}
\end{equation}
With the rest of the parameters fixed, these size ratios are solely determined by the initial gas density $\ninit$, with higher densities leading to smaller SN bubbles.

Next, the collective effect of multiple SNe can be quantified by the overlap factor $Q$ \citep[][also known as the {\it porosity}]{McKeeOstriker_1977_TheoryInterstellar,Fielding_2018_ClusteredSupernovae},
\begin{equation} \label{eqn:Q_def}
    \begin{aligned}
    Q &\equiv \nSNdot V_{\rm fade} t_{\rm fade} \\
      &\approx 1.389 ~ n_2^{0.02} \epsilon_{\rm SF, -1} ~ E_{51}^{1.28}T_4^{-13/10} \left(\frac{m_{\star/\rm SN}}{100\,\Msun}\right)^{-1},
    \end{aligned}
\end{equation}
where $V_{\rm fade} \equiv (4\pi/3) R_{\rm fade}^3$.
Thus, $Q$ indicates the expected number of additional SNe occurring within the fadeaway volume of a single remnant during its fadeaway time, and is a measure of the tendency for SN remnants to overlap and merge.
Interestingly, $Q$ is proportional to $\epsilonSF$, but is nearly independent of the initial gas density $\ninit$.
That is to say, $(Q, \RSNBondi)$ form an almost-orthogonal coordinate system in the ($\epsilonSF$, $\ninit$) parameter space, which allows us to separate the effects of individual versus collective SN feedback.

Looking back at Figure~\ref{fig:paras_survey_Bondi_ratio}, we can now translate the division of the parameter plane into the threshold values of $Q$ and $\RSNBondi$.
The transition towards strong feedback occurs at $Q \sim 0.6-1$: above this threshold, the SN remnants overlap and merge, leading to a thermal runaway and the formation of a dominant hot phase in the ISM.
The separation between low-density and high-density regimes corresponds to $\RSNBondi \sim 3$ or $\RSNcool/\RBondi \sim 1$.
At lower densities, the fadeaway radius far exceeds $\RBondi$, and a single SN explosion can strongly disturb the gas within the Bondi radius;
in contrast, when the density is high, radiative losses become significant before the remnant expands beyond the Bondi scale, and the bubble size becomes comparable to or smaller than $\RBondi$.

Now that we have identified the two key parameters and their critical values, $\RSNBondi \sim 3$ and $Q \sim 1$, we can divide the parameter plane into four quadrants, and explain the accretion behavior in each regime.

\begingroup
\setlength{\leftmargini}{2em}
\begin{enumerate}
    \item \textbf{Low-density, weak-feedback regime}\\*
    $\RSNBondi \gtrsim 3,\; Q \lesssim 1 \quad\longrightarrow\quad \dot{m}_{\rm Bondi} \lesssim 1$\\*
    Individual SN bubbles are large enough to strongly disrupt the gas within the Bondi radius, but the low SN rate provides sufficient time for the gas to recover between events. As a result, the accretion rate exhibits large fluctuations but remains close to the Bondi value on average.
    \item \textbf{Low-density, strong-feedback regime}\\*
    $\RSNBondi \gtrsim 3,\; Q \gtrsim 1 \quad\longrightarrow\quad \dot{m}_{\rm Bondi} \ll 1$\\*
    In this regime, the combination of large SN bubbles and frequent explosions leads to a highly porous medium dominated by hot gas. The accretion rate is strongly quenched, often falling well below the Bondi value.
    \item \textbf{High-density, weak-feedback regime}\\*
    $\RSNBondi \lesssim 3,\; Q \lesssim 1 \quad\longrightarrow\quad \dot{m}_{\rm Bondi} \gtrsim 1$\\*
    Here, individual SN bubbles are small, and the overlap is also insignificant. The SN feedback only mildly perturbs the dense gas, allowing the gas to be smoothly accreted onto the black hole at rates close to the Bondi value.
    \item \textbf{High-density, strong-feedback regime}\\*
    $\RSNBondi \lesssim 3,\; Q \gtrsim 1 \quad\longrightarrow\quad \dot{m}_{\rm Bondi} \gtrsim \mathcal{O}(10)$\\*
    This regime is particularly non-trivial. The frequent SN events create a porous medium with a dominant hot phase, but the dense cold gas structures formed by SN-driven compression can survive between the small-scale bubbles and efficiently feed the black hole. As a result, the accretion rate can be largely enhanced over the Bondi value, especially in the case of strong compression/high density.
\end{enumerate}
\endgroup

In short summary, we transformed the 2D parameter space of ($\epsilonSF$, $\ninit$) into two dimensionless parameters, ($Q$, $\RSNBondi$), which allows us to more intuitively understand the accretion behavior under the influence of individual and collective SN feedback.

\subsection{Approximate Similarity of Rescaled~Accretion~Flows} \label{sec:BH_mass_scaling}

\begin{figure*}[t]
\centering
\includegraphics[width=\linewidth]{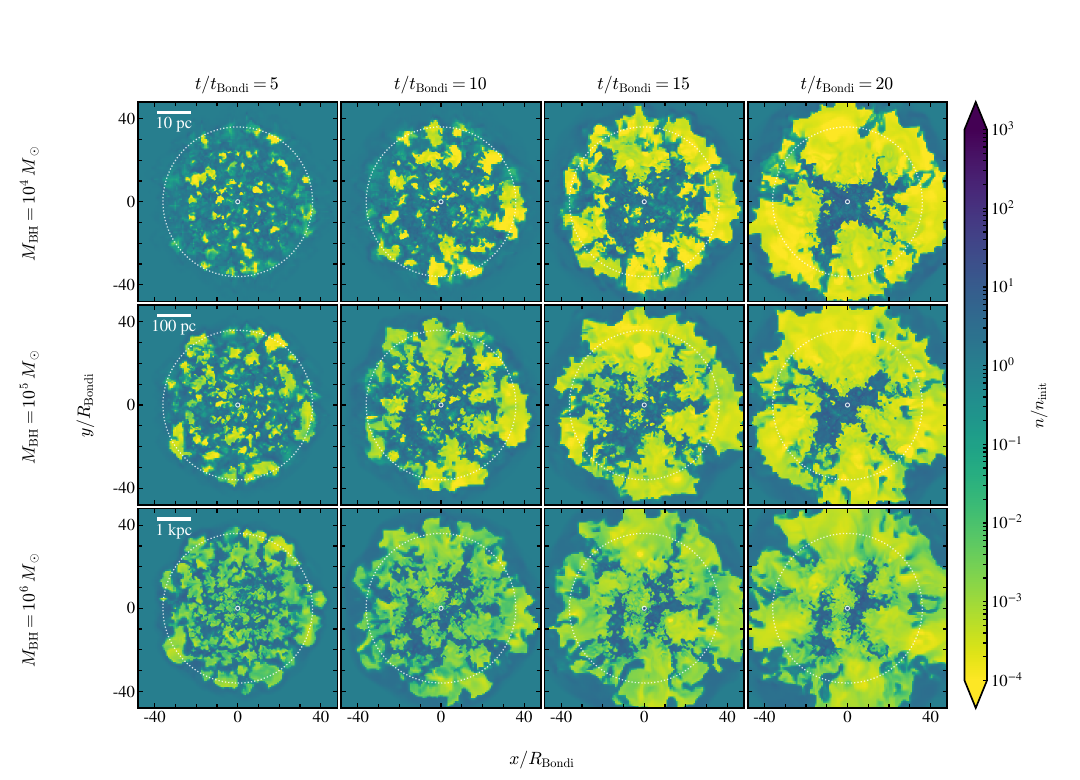}
\caption{
    The time evolution of the gas density in three simulations with different black hole masses ($\MBH = 10^4, 10^5, 10^6~\Msun$, from top to bottom).
    The parameters $\ninit$ and $\epsilonSF$ are scaled according to the scaling relation Equation~\ref{eqn:similarity_relation}.
    The box size $L$ and the simulation time $t_{\rm sim}$ are scaled with $\RBondiinit$ and $\tBondiinit$, both proportional to $\MBH$.
    Density is normalized by the initial density $\ninit$ in each case.
    The morphology of the gas around the black hole is remarkably similar across the three cases, despite the BH mass and all the scales varying by two orders of magnitude, and density varying by five orders of magnitude.
}
\label{fig:similarity_slices}
\end{figure*}

\begin{figure*}
    \centering
    \includegraphics[width=0.8\linewidth]{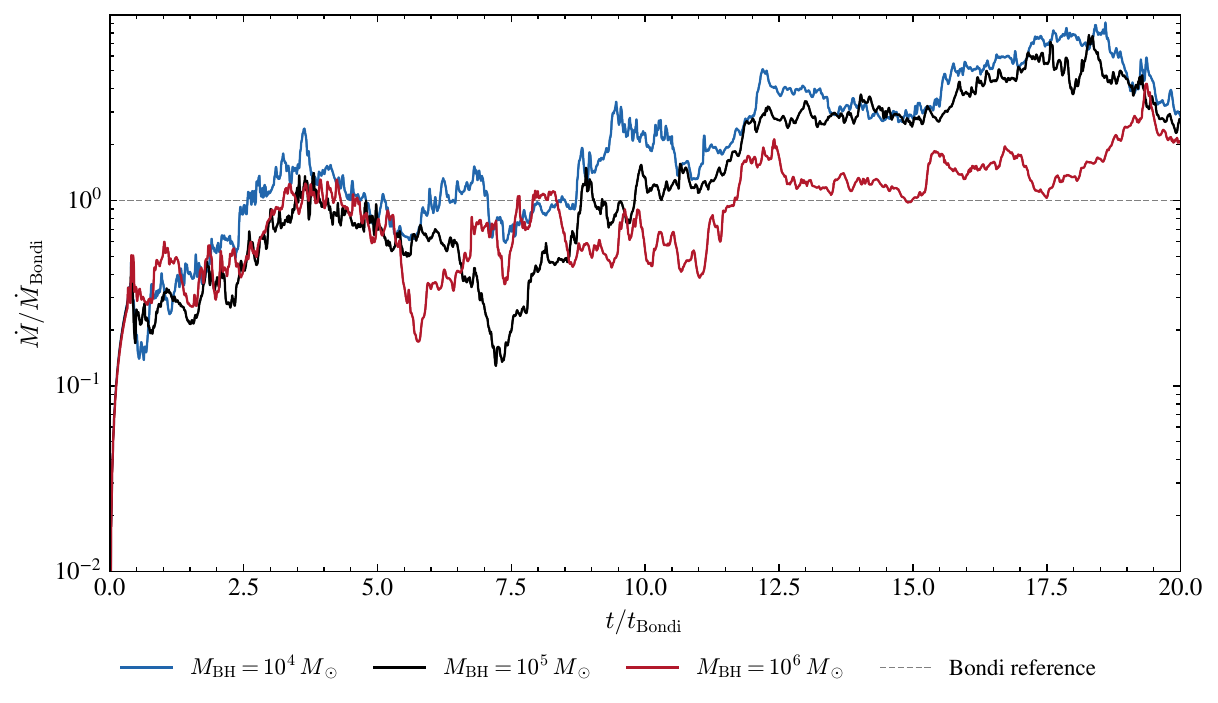}
    \caption{
    Time evolution of the Bondi-normalized accretion rate $\dot{m}_{\rm Bondi} \equiv \dot{M}/\MdotBondi$ for the three simulations with different black hole masses ($\MBH = 10^4, 10^5, 10^6 \, \Msun$) and scaled parameters according to the scaling relation Equation~\ref{eqn:similarity_relation}.
    The time is normalized by the initial Bondi timescale $\tBondiinit$, which is proportional to $\MBH$.
    Despite the BH mass varying by two orders of magnitude, the accretion history shows similar behavior across the three cases, demonstrating the validity of the similarity relation in predicting the accretion behavior across different mass, time and length scales.
    }
    \label{fig:similarity_hst}
\end{figure*}

In Section~\ref{sec:mbh1e5}, we focused on the 2D parameter plane of black hole mass $\MBH = 10^5~\Msun$.
In this section, we introduce the black hole mass dependence as the third dimension of the parameter space.

Our primary interest is the gas dynamics on spatial scales around the Bondi radius $\RBondi$ and on the corresponding dynamical timescale $\tBondi$.
Since both quantities scale linearly with $\MBH$, the physical reference scales of the simulation setup and the resolution vary with BH mass.
When $\MBH$ increases while keeping $\ninit$ and $\epsilonSF$ fixed,
the Bondi radius expands but the physical size of individual SN bubbles does not scale accordingly.
Thus, SN remnants within the Bondi radius become too small to be properly resolved, and their dynamical impact on the gas cannot be accurately captured unless finer grid cells are employed.
Conversely, when $\MBH$ decreases, the Bondi radius shrinks while the SN bubble size remains fixed in physical units, effectively improving the relative resolution of individual SN remnants.
In this case, explosions occurring within or near the Bondi radius can then easily exceed $\RBondi$ and results in a trivial yet strong suppression of accretion.
Therefore, varying $\MBH$ at fixed $\ninit$ and $\epsilonSF$ leads to a mismatch between the Bondi scale and the SN bubble scale, and is also technically unfeasible.

Instead, we propose a \enquote{similarity transformation} that allows us to scale the simulation setup with $\MBH$ while preserving the relative size of SN bubbles and the Bondi radius $\RSNBondi$, as well as the overlap factor $Q$.
We use the \suitename{Paras-Survey} run with the fiducial physical parameters (\casename{PS\_n2\_eps-1.0}) as a reference case, and then vary the black hole mass by one order of magnitude below and above this reference, considering $\MBH = 10^4$ and $10^6~\Msun$.
For each BH mass, the initial gas density $\ninit$ and star formation efficiency $\epsilonSF$ are scaled according to
\begin{equation} \label{eqn:similarity_relation}
\ninit \propto \MBH^{1/\eta}\quad {\rm and} \quad \epsilonSF \propto M_{\rm BH}^{-4-3/(2\eta)},
\end{equation}
where $\eta=-0.37$ is the power-law index in $R_{\rm fade} \propto \ninit^{\eta}$ (Equation~\ref{eqn:SN_fade}).
This transformation preserves $Q$ and $\RSNBondi$ by construction, and also pinned the total SN event number in the simulation.
All the spatial and time scales in the setup (including the box size $L$, the SN allow radius $\RSNallow$, the grid resolution $\Delta x$, and the simulation duration $t_{\rm sim}$) are linearly scaled with $\MBH$.
Importantly, we keep the same random seed for injecting SN events across these runs, so that the locations and time interval of successive SN events are kept unchanged in Bondi units, enabling direct comparison of gas morphology across different $\MBH$ cases.
The reference and the \suitename{Mass-Scaling} cases are listed in Table~\ref{table:simulation_suite}.

In Figure~\ref{fig:similarity_slices}, we present the time evolution of the gas density slices at 4 snapshots in each run.
Despite the black hole mass, time and length scales changed across two orders of magnitude, the overall gas morphology exhibits remarkable similarity across the three cases, especially between the $\MBH = 10^4$ and $10^5 \Msun$ cases.
In particular, the relative size and orientation of the dense filaments and clumps surrounding the black hole are strikingly similar, and the large-scale cavity structures are also comparable.

When we compare the three runs at early times in more detail, we notice that beyond the similarity, there are indeed some residual differences in the gas morphology.
For the case with larger $\MBH$ (and correspondingly, lower $\ninit$, larger $L$), the SN bubbles are slightly larger and more overlapping.
This difference becomes amplified as time evolves, due to the self-enhancing behavior of SN feedback in $Q \gtrsim 1$ regime, and eventually leads to a more porous ISM and leave a gap inside the dense structures in the $\MBH = 10^6~\Msun$ case, compared to the other two cases.
Such differences are expected, since the system is highly non-linear and chaotic, and many other dimensionless parameters (e.g., $\RSNcool/\RBondi$, the normalized SN energy, etc.) are not identical under the similarity transformation (Equation~\ref{eqn:similarity_relation}).
Nevertheless, the overall gas morphology already exhibits satisfying similarity across orders of magnitude in $\MBH$ and $\ninit$, which is a non-trivial discovery.

A more quantitative comparison is presented in Figure~\ref{fig:similarity_hst}, where we plot the time evolution of the Bondi-normalized accretion rate, $\dot{m}_{\rm Bondi} \equiv \dot{M}/\MdotBondi$, for the three simulations.
The elapsed time is normalized by the initial Bondi timescale $\tBondiinit$, enabling a direct comparison across different $\MBH$.
The accretion history shows qualitatively similar behavior in all three cases, including comparable timing and amplitude of the accretion bursts and dips, as well as an overall long-term enhancement relative to the Bondi rate.
The largest deviation is observed in the $\MBH = 10^6~\Msun$ case, which shows a lower accretion rate than the other two cases at late times, associated with the disruption of the dense central gas as seen in the density slices (Figure~\ref{fig:similarity_slices}).
Even though, the time-average Bondi ratio in the three cases, $\left<\dot{m}_{\rm Bondi}\right> \simeq 4.20, 3.33, 1.42$ for $\MBH = 10^4, 10^5, 10^6~\Msun$, respectively, are still comparable within a factor of $\sim 3$, remarkably smaller than the variation of $\MBH$ and $\ninit$ across the three cases.
We therefore find that the similarity relation given by Equation~(\ref{eqn:similarity_relation}) provides a satisfactory description of the gas morphology and accretion behavior across different black hole masses and their associated time and length scales.
This result serves as a non-trivial validation of our physical interpretation that the two dimensionless parameters, $Q$ and $\RSNBondi$, have captured the essential physics governing the accretion dynamics.

Moreover, the similarity relation provides a useful guidance for setting up practical simulations with different BH masses, and also provides a powerful tool to extrapolate the results obtained for a particular BH mass (e.g., $\MBH = 10^5~\Msun$ in this study) to other BH masses.

\section{Discussion} \label{sec:discussion}

\subsection{Conditions for Super-Eddington Accretion under SN and AGN Feedback}

In Section~\ref{sec:parameter_survey}, we examine how the BH accretion rate depends on
the overlap factor of SN bubbles $Q$ and the size ratio $\RSNBondi$.
For each BH mass, when the ambient gas density is sufficiently high such that $\RSNBondi \lesssim 3$,
Bondi-scale inflow can persist even under strong SN feedback ($\epsilonSF \gtrsim 0.1$) with a large overlap factor ($Q \gtrsim 1$).
In this regime, the BH growth rate remains comparable to the Bondi rate or even higher values due to gas compression driven by multiple SNe.
The corresponding density threshold is derived from Equation~(\ref{eqn:R_ratio}) as
\begin{equation} \label{eqn:density_condition}
    \ninit \gtrsim 5.66\times 10^1~\percc ~M_5^{-2.70} E_{51}^{0.86} T_4^{2.16}.
\end{equation}

Although AGN feedback is not included in the present work, it is worth noting that the possibility of super-Eddington accretion in dense environments has been studied in previous work \citep[e.g.,][]{Jiang_2014,Park_2016,Regan_2019,Takeo_2020,Inayoshi_2022a,Massonneau_2023,Shi_2024}.
In particular, radiation hydrodynamic simulations performed by \citet{Inayoshi_2016_HyperEddingtonAccretion} showed that the impact of AGN radiative feedback is determined by a comparison between the Bondi radius and the size of \ion{H}{2} region ($R_{\rm HII}$) produced by the accreting BH, analogous to the comparison between the Bondi radius and the SN-heated region discussed above.
When the ionized front expands to the exterior of the Bondi scale, photoionization and heating make the surrounding gas gravitationally unbound and strongly prevent mass inflow from the larger scales \citep{Milosavljevic_2009,Park_Ricotti_2011,Park_Ricotti_2012}.
In contrast, when the ionized region remains confined within the Bondi radius, radiative feedback fails to halt the gas inflow and rapid accretion becomes possible.
The corresponding condition ($R_{\rm Bondi}>R_{\rm HII}$) is expressed as
\begin{equation} \label{eqn:density_condition_hyperEdd}
    \ninit \gtrsim 6.4\times 10^3~\percc ~M_5^{-1} T_{4}^{3/2} T_{\rm HII,4}^{0.42},
\end{equation}
where $T_{\rm HII,4} \equiv T_{\rm HII}/10^4~{\rm K}$ is the temperature inside the \ion{H}{2} region.

Under this condition, efficient radiative recombination suppresses the expansion of the H~{\sc ii} region and confines the ionized gas within the Bondi radius.
Neutral gas can then continue to flow inward and accumulate outside the ionized region, forming a dense shell at $R_{\rm HII}\lesssim r\lesssim \RBondi$ \citep{Takeo_2018}.
As the inner ionized gas is gradually depleted by accretion, the surrounding dense shell collapses and feeds the BH at rates approaching the Bondi rate, reaching $\sim \mathcal{O}(100) \MdotEdd$ \citep[see also][]{Park_2016,Inayoshi_2022a}.

\begin{figure}
    \centering
    \includegraphics[width=\columnwidth]{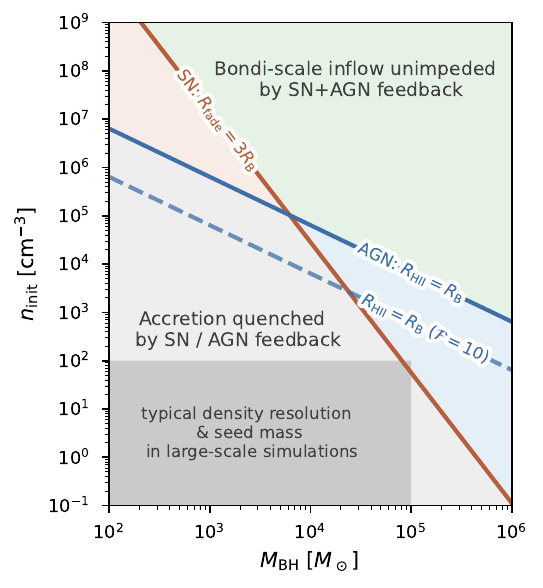}
    \caption{
        Critical conditions for unimpeded Bondi-scale accretion in the $\MBH$--$\ninit$ parameter space under the influence of SN and AGN feedback.
        The solid boundaries indicate the theoretical ambient density thresholds set by comparing the Bondi radius $\RBondi$ with the characteristic size of the feedback regions: the SN fadeaway radius ($R_{\rm fade} = 3\RBondi$, Equation~\ref{eqn:density_condition}) and the AGN photoionization radius ($R_{\rm HII} = \RBondi$, Equation~\ref{eqn:density_condition_hyperEdd}).
        The thresholds are evaluated for $E_{51}=T_4=T_{\rm HII,4}=1$.
        In the parameter regime above these critical lines (shown in green), the ambient medium is sufficiently dense to confine both the SN and AGN feedback-driven bubbles, permitting continuous gas inflow toward the black hole.
        On the opposite side, the light-gray region indicates the parameter space where either SN or AGN feedback can easily quench accretion.
        The dark-gray region marks the typical density resolution limits and seed black hole masses adopted in large-scale cosmological simulations, illustrating why early black hole growth is predominantly quenched in such models.
        The red and blue regions indicate where BH accretion is strongly disrupted by SN and AGN feedback, respectively.
        The dashed line shows the modified AGN feedback threshold for an assumed SN-driven density enhancement factor of $\mathcal{F}=10$, which illustrates how SN-driven compression may effectively lower the ambient density required to overcome AGN radiation feedback.
    }
    \label{fig:compare_with_super_edd}
\end{figure}

Figure~\ref{fig:compare_with_super_edd} summarizes the critical conditions for the onset of efficient Bondi accretion in dense environments under SN and AGN feedback.
For AGN radiative feedback, we show two representative thresholds: the original criterion of Equation~(\ref{eqn:density_condition_hyperEdd}), and a modified criterion whose density threshold is reduced by a factor of $\mathcal{F}=10$.
The factor $\mathcal{F}$ parameterizes a local density enhancement near the Bondi radius caused by SN-driven multiphase structure, thereby lowering the required initial ambient density for efficient accretion.
Comparing this criterion with the density threshold for SN-regulated accretion (Equation~\ref{eqn:density_condition}), we obtain the transition between the SN-feedback-dominated and AGN-feedback-dominated regimes. Equating the two thresholds yields a critical BH mass
\begin{equation}
    M_{\rm BH,crit} \simeq 6.22 \times 10^3\,\Msun\,E_{51}^{0.51} T_{4}^{0.39} \mathcal{F}^{0.59} T_{\rm HII,4}^{-0.25},
\end{equation}
and a corresponding critical gas density
\begin{equation}
    n_{\rm crit} \simeq 1.03 \times 10^5\,\percc\,E_{51}^{-0.51} T_{4}^{1.11} \mathcal{F}^{-1.59} T_{\rm HII,4}^{0.67}.
\end{equation}
The upper-right region represents conditions where neither SN nor AGN feedback can suppress gas inflow from the Bondi scale, while BH accretion in the lower-left region is strongly quenched by both mechanisms.
The dark-gray shaded area shows the density resolution and BH seed mass commonly adopted in large-scale galaxy simulations ($n_{\rm lim}\lesssim 10-100~{\rm cm}^{-3}$ and $M_{\rm BH,seed}<10^{3-5}~\Msun$).
These parameters fall within the feedback-limited regime and may explain why early BH growth is often prevented in such simulations.

The two intermediate regimes are particularly interesting.
In the upper-left region (lower $\MBH$ and higher $\ninit$), AGN radiation is unable to disrupt the gas around the Bondi radius, while frequent SNe create hot cavities and turbulent structures that suppress accretion.
In contrast, the lower-right region (higher $\MBH$ and lower $\ninit$) leads to inefficient SN feedback. Our simulations suggest that SN-driven turbulence can still enhance the local gas density near the Bondi radius by a factor of $\mathcal{F}\simeq 10$ (see also the simulation results for \casename{HR\_n3\_eps-1.0}).
In this regime, the impact of AGN radiation feedback becomes highly non-trivial because the surrounding medium is multiphase, clumpy, and anisotropic.
Ionizing photons may preferentially escape through low-density channels formed by multiple SNe, while dense filaments may remain self-shielded and continue feeding the BH \citep{Trebitsch_2018_EscapeIonizing,Barai_2012_MultiphaseNonspherical,Takeo_2018}.
More investigations will be left to future work.

\subsection{Implications for Rapid Black Hole Growth at~High~Redshift}

\begin{figure*}
    \centering
    \includegraphics[width=\textwidth]{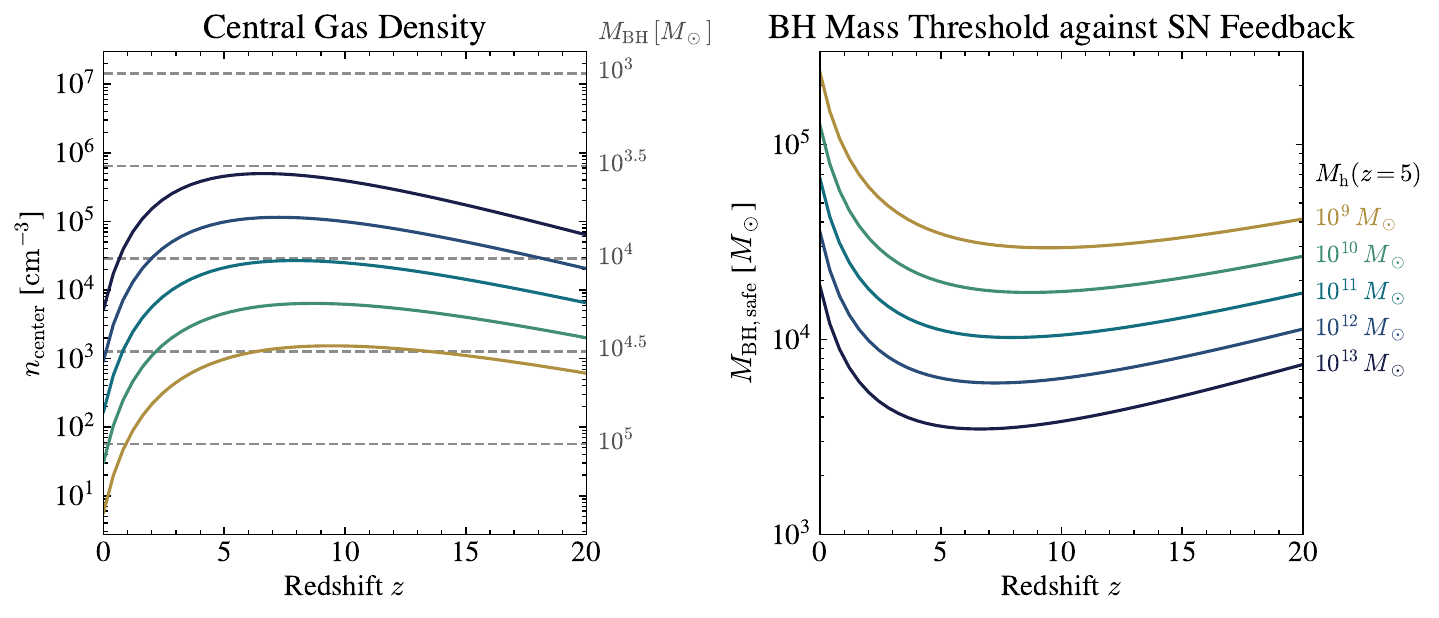}
    \caption{
    Cosmological evolution of the nuclear disk density and the ``safe'' BH mass against SN feedback along selected host-halo assembly histories.
    The curves are evaluated with $f_{\rm d,0.3}=\bar{\lambda}=T_4=E_{51}=1$.
    \textit{Left:} The non-monotonic evolution of the central gas density $n_{\rm center}$ in proto-galactic disks for halo assembly histories reaching $M_{\rm h}=10^{9-13}~\Msun$ at $z=5$. The horizontal dashed lines indicate the critical density thresholds required to prevent SN bubbles from disrupting the Bondi-scale accretion flow for specific initial BH masses (Equation~\ref{eqn:density_condition}).
    \textit{Right:} The corresponding ``safe'' BH mass threshold $M_{\rm BH, safe}$ as a function of redshift.
    Comparison with typical seed masses suggests that light seeds ($M_{\rm BH,seed}\simeq10^{2-3}~\Msun$) generally begin below $M_{\rm BH,safe}$ and remain regulated by SN feedback until their host halos develop sufficiently dense nuclei, whereas heavy seeds ($M_{\rm BH,seed}\simeq10^{4-5}~\Msun$) may begin above the threshold, avoid strong SN suppression, and enter rapid growth at earlier times.
    }
    \label{fig:cosmo_evolution}
\end{figure*}

We next apply our results to the growth of massive BH seeds in high-redshift protogalaxies.
We consider a BH embedded in the dense gaseous nucleus of a dark-matter (DM) halo with mass $M_{\rm h}$
and virial temperature of $T_{\rm vir}\gtrsim 10^4~{\rm K}$.
Cosmological simulations indicate that gas in such halos efficiently cools and settles into a rotationally supported disk at the halo center \citep[e.g.,][]{Wise_2007,Regan_2009}.
Following previous studies \citep[][and references therein]{Inayoshi_2026_SpectralUniformity}, we model the gas distribution as $n(r,z)=n_{\rm center} \exp(-2r/R_{\rm d}){\rm sech}^2(z/\sqrt{2}z_0)$,
where $(r,z)$ are the cylindrical coordinates, $R_{\rm d}=\lambda_{\rm dm}R_{\rm vir}$ is the disk radius, $\lambda_{\rm dm}$ is the halo spin parameter, $R_{\rm vir}$ is the halo virial radius, and $z_0$ is the vertical scale height \citep{Oh_Haiman_2002}.
Assuming that a fraction $f_{\rm d}$ of the baryonic mass is concentrated in the disk, the central gas density becomes
\begin{equation} \label{eqn:n0_cosmo}
    n_{\rm center} \simeq 3.2 \times 10^4~\percc~f_{\rm d,0.3}^2 \bar{\lambda}^{-4} T_4^{-1} M_{\rm h,8}^{2/3} \left(\frac{1+z}{21}\right)^4,
\end{equation}
where $f_{\rm d,0.3}=f_{\rm d}/0.3$ and $\bar{\lambda}=\lambda_{\rm dm}/0.05$ \citep{Mo_1998}.
This density estimate allows us to directly connect the accretion criteria derived in the previous sections to the cosmological evolution of protogalaxies.
To follow the evolution of the host halo, we adopt the mass assembly rate \citep{Fakhouri_2010},
\begin{align}
    \dot{M}_{\rm h} \simeq 9.4 \times 10^3 \Msun \text{yr}^{-1} M_{\rm h,12}^{\beta+1} \left(\frac{1+z}{10}\right)^{5/2},
     \label{eqn:halo_growth}
\end{align}
with $\beta \simeq 0.03$ at $z>5$ \citep{Dekel_2025}.
Integrating this equation yields the halo growth history $M_{\rm h}(z)$, from which we evaluate the evolution of the central gas density and the resulting BH growth thresholds.

The left panel of Figure~\ref{fig:cosmo_evolution} shows the evolution of the central gas density as a function of redshift for several halo assembly histories reaching $M_{\rm h}=10^{9-13}~\Msun$ at $z=5$.
The horizontal dashed lines mark the critical densities for the labeled BH masses, above which SN bubbles are unable to disrupt the Bondi-scale accretion flow.
The density gradually rises at high redshift as halos assemble, peaks, and then declines due to cosmic expansion.
More massive halos forming in rarer and denser environments reach higher $n_{\rm center}$ values and experience the decline at a later epoch.
At $z\simeq 4-7$, when high-redshift AGN populations such as LRDs emerge, the galactic central density spans $n_{\rm center}\simeq 10^3-10^6~\percc$.

Applying these densities to the SN feedback criterion
(Equation~\ref{eqn:density_condition}), we compute the ``safe'' BH mass $M_{\rm BH,safe}$, defined as the threshold above which SN bubbles do not significantly disturb the gas within the Bondi radius, and show its evolution in the right panel of Figure~\ref{fig:cosmo_evolution}.
At $z>5$, $M_{\rm BH,safe}$ varies weakly with redshift and ranges over $\simeq 3.5\times10^3-4.1\times10^4~\Msun$, consistent with the typical masses predicted for heavy seed BHs.
This framework implies two distinct growth pathways. Light BH seeds ($M_{\rm BH,seed}\simeq 10^{2-3}~\Msun$) born at high redshifts initially fall below $M_{\rm BH,safe}$ and experience slow growth due to SN feedback until their host halos become sufficiently massive.
In contrast, heavy seeds ($M_{\rm BH,seed}\simeq 10^{4-5}~\Msun$) can start above $M_{\rm BH,safe}$ and undergo rapid growth at birth, potentially explaining the over-massive BHs observed at high redshift by JWST \citep[e.g.,][]{Harikane_AGN_2023,Pacucci_2023,Maiolino_2024_JADESDiverse,Kocevski_2025,Hu_2025}.

There are several limits to this simple model.
First, we assume spherical symmetry. In a real galaxy, SN bubbles might break out of the disk, which would reduce their ability to stop accretion.
Second, our model does not include gas self-gravity.
In a real system, gas might fragment into stars instead of staying in a smooth disk, which could change the central density.
Future 3D simulations will be needed to test these analytical results in more complex environments.

\subsection{Implications for Little Red Dots}
\label{sec:discussion_LRD}

The dense, multiphase nuclear environment found in our simulations may also be relevant to the physical nature of little red dots (LRDs) recently discovered by JWST.
As briefly discussed in Section~\ref{sec:introduction}, LRDs are compact red sources at high redshifts, often associated with broad Balmer emission lines and possibly rapidly accreting or overmassive BHs \citep[e.g.,][]{Kokorev_2024,Matthee_2024,Labbe_2025,Kocevski_2025,Juodzbalis_Mdyn_2025,CH_Chen_2025,Taylor_2025a}.
Although their nature is still under active debate, a broad class of recent models invokes dense gas surrounding the accreting BH to explain their unusual spectra, including Balmer breaks, Balmer absorption features, broad Balmer emission lines, weak X-ray emission, and red optical continua \citep[e.g.,][]{Inayoshi_2025_WeaknessXrays,InayoshiMaiolino_2025_ExtremelyDense,Graaff_2025_RemarkableRuby,Kido_2025_BlackHole,Liu_2025_BalmerBreak,Rusakov_2026}.
In these interpretations, the observed LRD spectrum is shaped not only by the intrinsic accretion disk radiation, but also by reprocessing, absorption, and scattering in dense gas on unresolved nuclear scales.
A key theoretical question is therefore how such a dense gas reservoir can be formed and maintained around a growing BH in a young galaxy, where intense star formation and SN feedback are also expected.

Our simulations provide a possible dynamical route to such a gas-rich nuclear environment.
In the high-density regime where $\RSNBondi \lesssim 3$, individual SN remnants cool efficiently, limiting their expansion.
Even when the overlap factor is large, $Q\gtrsim 1$, the resulting SN-driven turbulence does not immediately evacuate the Bondi-scale gas.
Instead, overlapping shocks sweep up the ambient medium into dense cold filaments and clumps, which survive inside the hot, volume-filling bubbles and continue to feed the central BH.
In our densest simulations, the gas density at $r\simeq 0.1~\pc$ reaches
$n \gtrsim 10^7~\percc$, and the line-of-sight hydrogen column density through the nuclear region can reach
$N_{\rm H} \gtrsim 10^{23 \text{--} 24}~{\rm cm^{-2}}$.
These values should not be interpreted as direct predictions for the Balmer-line emitting or absorbing gas, because many dense-gas spectral models for LRDs require still higher densities on smaller scales, $n_{\rm H}\sim 10^{8-11}~\percc$ \citep[e.g.,][]{InayoshiMaiolino_2025_ExtremelyDense,Yan_2026_BalmerTransition,Liu_2026_BalmerAbsorber,Sneppen_2026}.
Nevertheless, they show that SN-regulated protogalactic nuclei can naturally maintain a dense, clumpy, and obscuring gas reservoir on sub-pc to pc scales.
Such a reservoir may provide the outer feeding structure for the unresolved inner gas envelope, absorber, or broad-line region invoked in dense-gas interpretations of LRDs.

This SN-regulated gas reservoir may also sustain rapid BH growth.
In the same high-density regime, SN-driven compression increases the effective gas density near the Bondi radius and drives accretion rates comparable to or exceeding $\MdotBondi$, reaching super-Eddington values for several Myr in our simulations.
For a BH with $\MBH=10^5~\Msun$, a sustained supply rate of $\sim 10\MdotEdd$ corresponds to $\sim 2\times 10^{-2}~\Msunperyr$.
If a significant fraction of this Bondi-scale inflow is transported to the unresolved accretion disk, such a phase can substantially increase the BH mass on a $\sim 10~{\rm Myr}$ timescale and help massive seeds remain on an overmassive growth track.
Our results therefore suggest that the dense gas inferred in LRDs and rapid growth of their central BHs may be linked by the same dynamics: in sufficiently dense protogalactic nuclei, SN feedback does not necessarily destroy the fuel supply, but can first compress it into cold structures that feed the BH.

A related, more specific coevolutionary scenario has recently been proposed by \citet{Inayoshi_2026_SpectralUniformity}, in which LRDs are powered by a rapidly accreting BH embedded in a dense envelope and a coeval compact nuclear starburst.
In that model, the BH envelope produces the red optical component, the young stellar population supplies the blue UV continuum, and subsequent SNe eventually expel gas from the nucleus and terminate the LRD phase.
Our simulations may fit into this picture by showing that, before cumulative feedback removes gas from the larger nuclear region, radiatively confined SNe in dense environments can compress the gas and help sustain the Bondi-scale inflow.
A more direct comparison with LRD observations will require simulations that zoom in to smaller radii and include AGN radiative feedback, photoionization, dust physics, and radiative-transfer calculations to synthesize Balmer-line profiles, Balmer breaks, and continuum spectral energy distributions.

\section{Summary} \label{sec:summary}

The existence of overmassive black holes in the early universe poses a significant challenge to standard models of BH seed growth.
Standard cosmological hydrodynamic simulations typically suggest that intense SN feedback in protogalactic environments clears out nuclear cold gas, severely quenching early BH accretion.
However, these large-scale simulations are often limited by spatial resolution and cannot simultaneously resolve the Bondi-scale gravitational inflow and the feedback from individual SN remnants, relying instead on sub-grid prescriptions to treat their coupling.
The central question remains whether SN feedback intrinsically quenches BH growth, or whether its effect fundamentally shifts once both scales are properly resolved.

To address this, we conducted a suite of idealized, high-resolution three-dimensional hydrodynamic simulations to directly capture the multi-phase coupling between BH accretion and SN-driven turbulence.
Without relying on sub-grid Bondi accretion or SN feedback prescriptions, our models explicitly resolve both the Bondi radius $R_{\rm Bondi}$ and individual SN remnants, including their Sedov-Taylor expansion and subsequent evolution through the cooling and fadeaway stages.
By systematically exploring the parameter space of initial ambient gas density $\ninit$, star formation efficiency (per free-fall timescale) $\epsilonSF$, and BH mass $\MBH$, we found that SN feedback does not always suppress BH accretion.
Instead, as $\epsilonSF$ increases, the accretion rate exhibits opposite trends in low- and high-density environments (see Figure~\ref{fig:paras_survey_Bondi_ratio}).
The transition between the two regimes is set by the scale contrast between the SN fadeaway radius and the Bondi radius, $\RSNBondi \equiv R_{\rm fade}/\RBondi \, \propto \ninit^{-0.37}$.

\begingroup
\setlength{\leftmargini}{2em}
\begin{itemize}
    \item \textbf{From intermittent disruption to quenching}\\*
    \textit{Low-density regime} ($\RSNBondi \gtrsim 3$)\\*
    In environments with inefficient radiative cooling ($\ninit \lesssim 10~{\rm cm}^{-3}$), individual SN bubbles expand beyond the BH sphere of influence.
    When the star formation efficiency is low, isolated SN explosions cause intermittent fluctuations in the accretion rate.
    Conversely, when the star formation efficiency is high (large $Q$), overlapping SN bubbles drive strong, global outflows that disrupt the gas within the Bondi radius, resulting in a severely suppressed time-averaged accretion rate consistent with standard cosmological models.

    \item \textbf{From near-Bondi to enhanced accretion}\\*
    \textit{High-density regime} ($\RSNBondi \lesssim 3$)\\*
    In dense environments ($\ninit \gtrsim 10^2~{\rm cm}^{-3}$), individual SN remnants cool efficiently and fade away at radii comparable to or smaller than the Bondi radius.
    Under low star-formation efficiencies, small-size SN bubbles cause only negligible perturbations onto the surrounding medium, allowing mass accretion near the Bondi rate.
    Crucially, under high star-formation efficiencies, multiple overlapping SN blast waves do not evacuate the gas globally.
    Instead, they sweep up and compress the medium into highly dense, cold filaments and clumps.
    These dense structures effectively penetrate the hot, volume-filling bubble network and continuously feed the central BH, dramatically amplifying the effective density at the inner boundary and providing the gas supply required for super-Eddington accretion.
\end{itemize}
\endgroup

These trends are fundamentally governed by two dimensionless parameters: the scale ratio $\RSNBondi$ and the SN overlap factor $Q \, (\propto \epsilonSF)$.
We demonstrated that as long as these two parameters are fixed by properly scaling $\ninit$ and the star formation efficiency with $\MBH$ (Equation~\ref{eqn:similarity_relation}), the multiphase gas morphology and the normalized accretion history exhibit remarkable self-similarity across BH masses ranging from $10^4~\Msun$ to $10^6~\Msun$.
This similarity validates the effectiveness of our theoretical arguments, and suggests that our results can be generalized to a wide range of BH masses.
Our results provide a natural physical pathway for heavy BH seeds embedded in dense protogalactic nuclei to bypass the traditional feedback bottleneck and undergo rapid, super-Eddington growth.
The dense, clumpy gas reservoir maintained by SN-driven compression may also provide the outer feeding structure for rapidly accreting BHs in little red dots.

Overall, SN feedback is not intrinsically a universal quenching mechanism: whether it suppresses, maintains, or enhances the gas supply toward a black hole depends on the complex interplay between SN feedback and BH gravitation, and requires a careful treatment of the multi-phase gas dynamics on the Bondi scale.
Cosmological galaxy-formation simulations that rely on sub-grid feedback models may over-interpret the SN effect on early BH growth if the proper physical scales and mechanisms are insufficiently resolved.

\begin{acknowledgments}
K.C. greatly thanks, in chronological order,
Luis Ho, Minghao Guo, Haojie Hu, Zhengrong Li,
Zhaohuan Zhu,
Hui Li,
Eve Ostriker,
Da Bi, Hongxuan Jiang,
Mark Krumholz,
Qingwen Wu,
Kentaro Nagamine, Aretaios Lalakos, John Wise,
Shigang Ou,
Eun-jin Shin, Sophie Koudmani, Martin Bourne, Vid Ir\v{s}i\v{c}, Debora Sijacki,
and Joop Schaye
for helpful discussions at various stages of this project.
He also thanks Kengo Tomida and Lile Wang for their advice on numerical implementation.
K.C. is grateful to Yue Liu for thoughtful advice at key moments and for steady support throughout this work.
K.I. acknowledges support from the National Natural Science Foundation of China (12573015, W2532003), the Beijing Natural Science Foundation (IS25003), and the China Manned Space Program (CMS-CSST-2025-A09).
This work is supported by the High-performance Computing Platform of Peking University.
Numerical computations were in part carried out on HPE Cray XD2000 at the Center for Computational Astrophysics, National Astronomical Observatory of Japan.
\end{acknowledgments}

\software{\Athenapp \citep{Stone_2020_AthenaAdaptive},
    \texttt{yt} \citep{Turk_2011_YtMulticode},
    \texttt{unyt} \citep{Goldbaum_2018_Unyt},
    \texttt{Astropy} \citep{Astropy_2013_Community,Astropy_2018_Project,Astropy_2022_Project},
    \texttt{NumPy} \citep{Harris_2020_ArrayProgramming},
    \texttt{SciPy} \citep{Virtanen_2020_SciPy},
    \texttt{Matplotlib} \citep{Hunter_2007_Matplotlib},
    \texttt{matplotlib-label-lines} \citep{Cadiou_2022_MatplotlibLabelLines}}

\clearpage
\appendix
\restartappendixnumbering

\section{Bondi Accretion Tests} \label{appendix:Bondi}

\begin{figure*}[htbp]
    \centering
    \includegraphics[width=\linewidth]{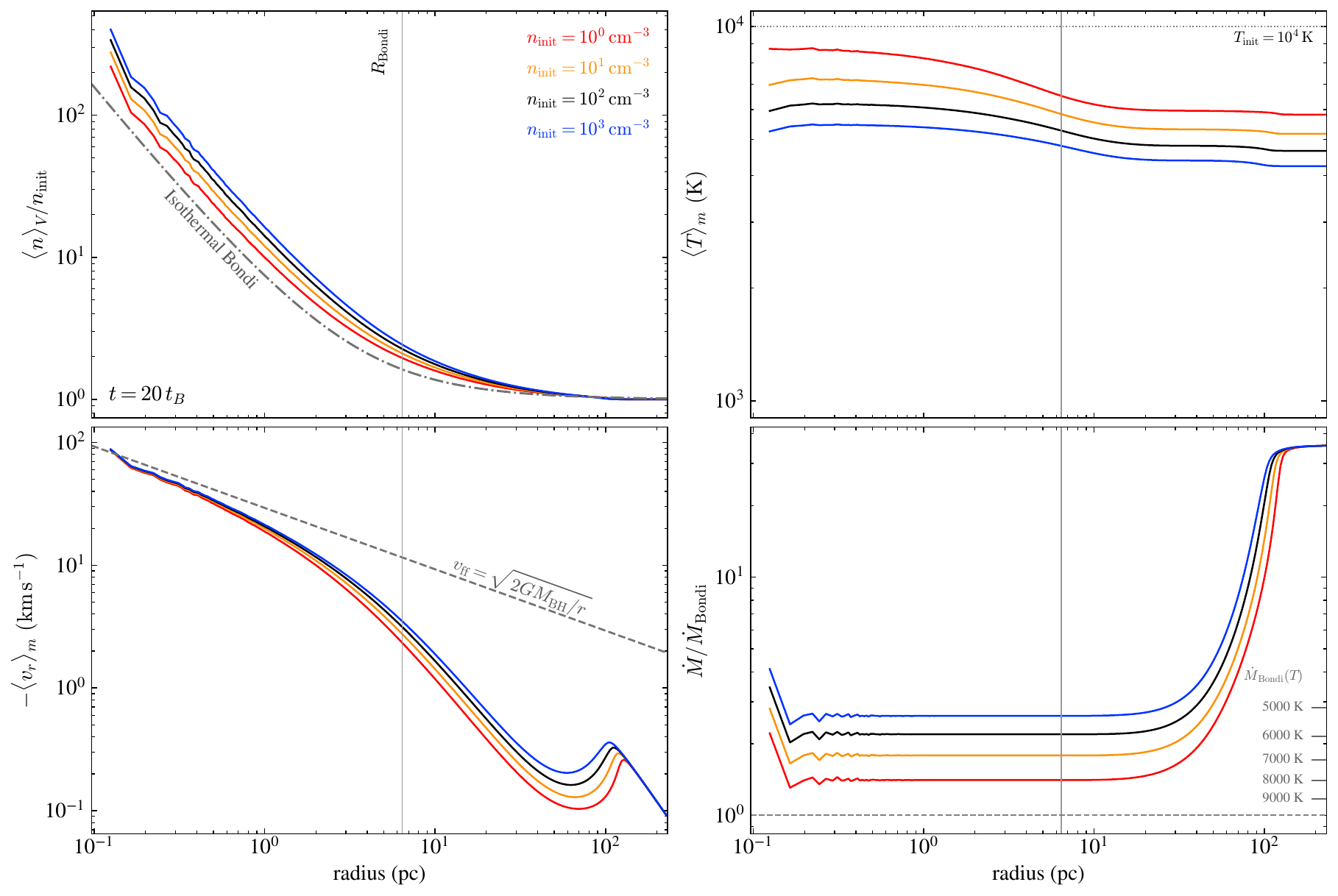}
    \caption{Radial profiles of the \suitename{no-SN} simulations at $t=20\tBondi$, with $\ninit=10^0$--$10^3~\percc$ distinguished by color.
    The panels show the volume-weighted density normalized by $\ninit$ (top left), mass-weighted temperature (top right), inward radial velocity (bottom left), and accretion rate normalized by the initial Bondi rate (bottom right).
    Vertical lines mark $\RBondi$.
    The gray reference curves show the isothermal Bondi density profile and free-fall velocity.
    In the bottom-right panel, the horizontal dashed line marks the initial Bondi rate, and the right-hand ticks indicate Bondi rates evaluated at the labeled temperatures.}
    \label{fig:no_SN_radial_profiles}
\end{figure*}

We use the \suitename{no-SN} simulations to check Bondi accretion with the adopted grid and sink prescription.
Figure~\ref{fig:no_SN_radial_profiles} shows the radial profiles at $t=20\tBondi$ for the four initial densities.
The simulations reproduce the characteristic Bondi density profile and inward acceleration, with a nearly constant accretion rate in the inner region.
The temperature varies only weakly with radius, supporting the use of the isothermal Bondi solution as a reference.

Radiative cooling lowers the gas temperature below its initial value of $10^4~{\rm K}$.
Higher-density gas cools more efficiently, reaching lower temperatures and higher accretion rates.
The mean accretion rates range from $1.4\MdotBondi$ to $2.6\MdotBondi$ across the sampled densities (Table~\ref{table:simulation_suite}), where $\MdotBondi$ is evaluated at the initial temperature.
These density-dependent \suitename{no-SN} rates provide a baseline for assessing the effects of SN feedback on accretion.

\bibliography{sample631,CKJ}  %
\bibliographystyle{aasjournal}

\end{document}